\documentclass[12pt]{article}

\usepackage{amsmath, amssymb}  
\usepackage{graphicx}          
\usepackage{geometry}          
\usepackage[hidelinks]{hyperref}          
\usepackage{authblk}           
\usepackage[utf8]{inputenc}
\usepackage[T1]{fontenc}
\usepackage{lmodern}
\usepackage{pdflscape}
\usepackage{adjustbox}
\usepackage{caption}
\usepackage{multirow}
\usepackage{longtable, booktabs, array, ragged2e, makecell, mathtools}

\usepackage[style=authoryear, backend=biber, uniquename=false]{biblatex}  

\usepackage[most]{tcolorbox}
\tcbset{
  colback=gray!10,    
  colframe=gray!60,   
  boxrule=0.5pt,
  arc=3pt,
  left=6pt,
  right=6pt,
  top=6pt,
  bottom=6pt
}
\tcbset{
  promptblue/.style={
    colback=blue!7,
    colframe=blue!60,
  }
}

\begin{document}

\title{The Misreading of Man: Readability, Intelligence, and Language Ideology
}
\author{}
\author[1]{AJ Alvero}
\author[2]{Wanjing Anya Ma}
\affil[1]{Cornell University}
\affil[2]{Stanford University}

\date{}  

\maketitle

\begin{abstract}
This paper examines the connections made between the aesthetic features of cultural objects and inferences made about the people who produce them, specifically through the associations people make between linguistic style and intellect. Generative AI has introduced a new dynamic to these otherwise tenuous connections, something we also consider here. We present results from a descriptive study of twelve large language models showing how generative AI likewise associates linguistic complexity, as measured through readability scoring, with intelligence. We then describe an experiment in which 1,154 participants were asked to evaluate college admissions essays and characteristics of their authors. As the grade level of the writing increased, readers were less likely to prefer the revision but showed little corresponding change in their assessments of the applicant's intelligence.
\end{abstract}


\clearpage

\section*{Introduction}

Through the televised debates between Hillary Clinton and Donald Trump ahead of the 2016 U.S. presidential election, audiences around the world became familiar with Trump's somewhat choppy, gruff way of speaking, characterized by short sentences, declarative outbursts, repetitions, and a heavy reliance on monosyllabic words. Trump's speaking style was notable for its departure from the formal, even slick ways of speaking some politicians employ, but it also became fodder for public discussions about his intellect. For example, \textit{Newsweek}\footnote{Link to article: \url{https://www.newsweek.com/trump-fire-and-fury-smart-genius-obama-774169}} reported that Trump ``communicates at the lowest grade level of the last 15 presidents,'' citing an analysis of presidential speech patterns. People have long made connections between the ways others speak and their intelligence \parencite[e.g.,][]{labov1972language,rickford2016language}, but in the digital era, taking someone's words, transforming them into machine-readable text, and subsequently analyzing that text to make inferences about the speaker is a relatively trivial exercise. One set of technologies in particular, readability scoring, has been used to make these kinds of inferences about Trump and other politicians \parencite{kayam2018readability}.

Readability scoring refers to a set of methods used to estimate how easy or difficult a given piece of text is to read. Some of the most widely used readability scoring methods in the U.S. incorporate simple measures of language, such as the number of syllables per word and words per sentence, into linear equations that estimate the grade level at which someone might be expected to read a given text (e.g., Flesch--Kincaid grade level; \cite{kincaid1975derivation}). Much of the early work on readability scoring was motivated by an interest in making scientific and educational materials accessible to larger segments of the population as literacy rates increased \parencite{drake2003encyclopedia,lively1923method}. Given these origins, it is notable that the same methods used to determine whether or not a second grader might be able to read a particular book could also be used to suggest that the President of the United States speaks at the level of a second grader, with the implications for what should be inferred about their intelligence made direct and obvious.

The extension of readability scoring to the study of intelligence is almost as old as some of the more popular readability formulas themselves. In two articles published in \textit{The Journal of Educational Research}, Lorge and Kruglov reported significant relationships between students' intelligence, the readability of their writing, and the ``general merit'' of their writing \parencite{lorge1950relationship,lorge1951relation}. Sociologists might be more familiar with the inverse of one of the assumptions underlying these analyses, namely that one's knowledge of relatively uncommon words could be used to estimate their intelligence, as is the case with the WORDSUM vocabulary test on the General Social Survey.\footnote{The WORDSUM vocabulary test, derived from a ``verbal intelligence'' screener developed by Thorndike and Lorge and fielded on the General Social Survey since 1974, includes words that vary considerably in how frequently they appeared in print, a characteristic strongly associated with the difficulty of the individual test items \parencite{dorius2016twentieth}.} More recently, experimental research has found that readers of scientific articles perceived the authors of more linguistically complex writing as more intelligent \parencite{markowitz2024complexity}. Given the long and contentious history of attempts to quantify human intelligence \parencite{gould1981mismeasure}, the relative ease with which we can now generate these kinds of estimates from the (digitized) language people produce warrants consideration.

How closely do our assessments of the aesthetic qualities of cultural objects correspond to the inferences we make about their producers? For example, many academics have likely had the experience of reading an article they thought was poorly written while simultaneously thinking quite highly of the intellect of its author or vice versa. Some might even identify the same characteristics of the writing (e.g., the extensive use of specialized terminology) in explaining both of these assessments. Conversely, considerable intellectual effort might go into explaining a particularly complicated phenomenon in terms that would be accessible to someone with little to no familiarity with it, an exercise many academics engage in regularly through teaching. How would readers of these different explanations assess the relative intelligence of their authors? And how might these assessments compare with their opinions about the quality of the writing itself?

Linguistic anthropologists have long been interested in how particular ways of speaking and writing come to be associated with particular kinds of people, a process often described in terms of indexicality \parencite{silverstein2003indexical,irvine2000ideology}. One language ideology relevant to our work is, as with the Trump example, the association of linguistic complexity with intelligence. Though the two are often conflated, recent research in cognitive neuroscience has demonstrated considerable independence between the neurological systems involved in language processing and those involved in various forms of reasoning \parencite{fedorenko2024language,mahowald2024dissociating,fedorenko2024language2,kean2026evidence}. Of particular interest to sociologists is the emphasis some of these researchers have placed on the communicative function of language, something that has occupied a fairly central position in sociological studies of interpersonal interaction \parencite{goffman1974frame,jerolmack2024frame}. From this perspective, the language someone uses to explain a complicated phenomenon to a colleague, for example, might differ considerably from the language that same person would use to explain it to an undergraduate student. Much of what we might infer about the relative intelligence of these two speakers from transcripts of their explanations could therefore be a function of whom they were speaking to.

The assumption that language reveals something about a person's intelligence informs how people use readability scores, including in organizational contexts like schooling. In turn, the apparent objectivity of a numerical score may lend credibility to that assumption \parencite{espeland2008sociology,saltelli2020ethics}. We consider three related language ideologies that facilitate these processes, the normality of language, acontextuality, and technolinguicism as a means to bridge our sociological inquiry with theories and perspectives primarily developed by linguists \parencite{lepp2025linguistic}. We examine how these ideologies inform the development and use of educational technologies through which students' language is evaluated.

With the widespread availability of generative artificial intelligence (AI), people can now also use digital technologies to modify their writing in anticipation of how others might evaluate them. Consider, for example, a high school senior working on their college admissions essays. Admissions essays are a genre that requires the author to present themselves as simultaneously unique, memorable, interesting, and intelligent. Studies of AI homogenization have shown that AI tends to shrink variation and diversity in text when compared to human written text \parencite{alvero2024hegemony}, but how would these same tools respond to requests to make someone sound ``smarter''? While the distinction between requesting general assistance with writing and revising with making the author seem more intelligent through their written language might seem inconsequential, college admissions essays are an interesting example of a genre of writing in which readers are explicitly tasked with making inferences about the people who wrote them \parencite{stevens2007creating,alvero2022linguistic}. An applicant might therefore have good reason to be interested in both the quality of their writing and what an admissions officer might infer about them from it, such as their intellectual capacity. Differences in how applicants write about themselves are predictive of differences in their SAT scores \parencite{alvero2021essay}. How much might our estimate of the same applicant's SAT score depend on which draft of their essay we read?

We use college admissions essays as a medium to explore questions about the relationships between written language, authorship, AI, and evaluation. In Study 1, we used 51 college admissions essays published by the \textit{New York Times} to compare the revisions LLMs suggested and subsequently implemented. We also compared differences between general requests for feedback and revision with prompts that specifically asked the model how to make the author sound more intelligent. When asked to provide a single suggestion for improving an essay, none of the three LLMs we examined suggested that applicants use longer words or sentences. When asked to provide a single suggestion to make the applicant sound ``smarter and more intelligent,'' between 96\% and 100\% of the suggestions made by each model involved doing so. We subsequently asked twelve LLMs to revise the essays and found that all twelve produced writing with higher average Flesch--Kincaid grade levels when asked to make the writing sound more intelligent than when simply asked to edit and revise it. Several of these models significantly reduced the grade levels of the original essays when given the latter instructions.

In Study 2, a preregistered survey experiment, 1,154 U.S. adults compared two drafts of a college admissions essay by the same student. We varied the change in readability level, how much of the essay participants read (either just the introduction of the essay or the full essay), and whether we informed them that AI had assisted with the revision. On average, participants thought the student sounded more intelligent in the revision, even when the grade level of the essay decreased, and the larger the increase in readability level, the less likely participants were to prefer the revision. However, we found little evidence of a corresponding change in their assessments of the student's intelligence. Among readers of the most extensively revised essays, 10.2\% thought the original was better written but the student sounded more intelligent in the revision. Only 1.6\% gave the opposite pair of ratings ($p < .001$). Informing participants that AI had been used to revise the essays had little influence on their average ratings of author intelligence, an interesting result given what we know about how people evaluate the competence and trustworthiness of those who use AI \parencite{reif2025penalty,schilke2025}. Participants also reported that the association between linguistic complexity and intelligence was more characteristic of how they thought other people and institutions evaluated writing than of their own beliefs about language and intelligence. Much of the sociological interest in linguistic variation has concerned the advantages associated with particular ways of speaking and writing. Our findings raise the possibility that some of the linguistic characteristics that confer intellectual distinction upon an author might also make their writing less appealing to the average reader despite people also assuming institutions (in our case, colleges and universities) prefer this style of writing.

\subsection*{Primer on Readability Scoring}

In the early 1900s, educational researchers interested in readability scoring set out to ``[place] the book on some scale of comprehensibility'' and to ``indicate to writers of books for specified populations the nature of the difficulty of their product'' \parencite{lorge1939predicting}. There were therefore at least two somewhat different objectives motivating early research on readability scoring. One involved developing a generalizable measure of how difficult a given piece of text was to read while the other involved determining how difficult that same piece of text might be for a particular group of readers. For example, a textbook written for undergraduate students might be particularly difficult for middle school students to read. \textcite{lorge1939predicting} suggested that controlling for the difficulty of reading materials through readability scoring in conjunction with ``a knowledge of the intellectual maturity of the reader'' could help reconcile some of these differences.

Though there are many readability scoring formulas, two of the most widely used in the U.S. are the Flesch reading ease score \parencite{flesch1948new} and the subsequent Flesch--Kincaid grade level score \parencite{kincaid1975derivation}. Rudolf Flesch, a prominent readability researcher and author of the popular education book \textit{Why Johnny Can't Read}, developed an equation that incorporated the average number of syllables per word and words per sentence in a given text, with higher scores indicating greater ease of reading. Interestingly, the adaptation of this equation to the U.S. educational grading system came about through a study conducted for the U.S. Navy. Using data from reading comprehension tests administered to 531 enlisted personnel attending four technical training schools, \textcite{kincaid1975derivation} recalibrated three existing readability formulas, including the Flesch reading ease score, to estimate the grade levels associated with reading various Navy training materials.

One advantage of the Flesch--Kincaid grade level score is how familiar its scale is to most people in the U.S. For example, describing a speech as having a Flesch reading ease score of 80 would likely mean very little to someone unfamiliar with readability research. Describing the same speech in terms of the grade level of a student who might be able to read it, however, requires relatively little additional explanation. Returning to the example of Trump, it is difficult to imagine that reporting the average number of syllables per word he used during a presidential debate would have generated quite as much interest in his intellect.

Readability scoring has been used in a wide variety of settings including military communications, insurance documents, journalism, advertising, and education \parencite{flesch1948new,klare1974assessing,kincaid1975derivation}. Many readers have likely encountered these measures through their incorporation into popular word processing and writing assistance software (e.g., Microsoft Word and Grammarly). Table~\ref{tab:readability} describes ten readability scoring formulas selected based on their prevalence in the literature and availability through popular software packages used for quantitative text analysis (e.g., \texttt{quanteda.textstats} in R and \texttt{textstat} in Python). Though the formulas vary in their construction, they are all essentially random variables constructed through some combination of the same three measures of language, the lengths of words and sentences and the relative frequency with which particular words are used in a language.

\begingroup
\setlength{\tabcolsep}{3pt}
\begin{longtable}{@{}p{2.75cm}p{1.5cm}>{\RaggedRight\arraybackslash}p{5cm}>{\Centering\arraybackslash}p{6cm}@{}}
\caption{Selected readability scoring formulas, their development, and the linguistic features used in their calculation.}
\label{tab:readability}\\
\toprule
\scriptsize \textbf{Name} & \scriptsize \textbf{Year} & \scriptsize \textbf{Background} & \scriptsize \textbf{Equation} \\
\midrule
\endfirsthead
\toprule
\scriptsize \textbf{Name} & \scriptsize \textbf{Year} & \scriptsize \textbf{Background} & \scriptsize \textbf{Equation} \\
\midrule
\endhead
\bottomrule
\endfoot

\scriptsize Flesch Reading Ease & \scriptsize 1948 &
\scriptsize Estimates reading ease using sentence length and syllables per word. Higher scores indicate easier reading. &
\scriptsize \makecell[c]{%
$206.835 - 1.015\,\tfrac{w}{s} - 84.6\,\tfrac{\text{syll}}{w}$\\
$w$=words,\; $s$=sentences,\; $\text{syll}$=syllables} \\ \addlinespace

\scriptsize Flesch--Kincaid Grade Level & \scriptsize 1975 &
\scriptsize Adapted the Flesch reading ease score using Navy reading comprehension tests and calibrated to U.S. grade levels. &
\scriptsize \makecell[c]{%
$0.39\,\tfrac{w}{s} + 11.8\,\tfrac{\text{syll}}{w} - 15.59$\\
$w$=words,\; $s$=sentences,\; $\text{syll}$=syllables} \\ \addlinespace

\scriptsize Gunning Fog & \scriptsize 1952 &
\scriptsize Developed for use in journalism and incorporates sentence length and the proportion of complex words. &
\scriptsize \makecell[c]{%
$0.4\!\left(\tfrac{w}{s} + 100\,\tfrac{\text{complex}}{w}\right)$\\
$w$=words,\; $s$=sentences\\ $\text{complex}$=3+ syllable words} \\ \addlinespace

\scriptsize SMOG & \scriptsize 1969 &
\scriptsize Estimates grade level using the number of polysyllabic words in a sample of 30 sentences. &
\scriptsize \makecell[c]{%
$1.0430\,\sqrt{30\,\tfrac{\text{poly}}{s}} + 3.1291$\\
$\text{poly}$=polysyllabic words (3+ syllables)\\ $s$=sentences} \\ \addlinespace

\scriptsize Automated Readability Index & \scriptsize 1967 &
\scriptsize Designed to facilitate automated calculation using characters per word and words per sentence. &
\scriptsize \makecell[c]{%
$4.71\,\tfrac{\text{chars}}{w} + 0.5\,\tfrac{w}{s} - 21.43$\\
$\text{chars}$=characters,\; $w$=words,\; $s$=sentences} \\ \addlinespace

\scriptsize Coleman--Liau & \scriptsize 1975 &
\scriptsize Uses letters and sentences per 100 words, avoiding syllable counts. &
\scriptsize \makecell[c]{%
$\text{CLI} = 0.0588\,L - 0.296\,S - 15.8$\\
$L=100\,\tfrac{\text{letters}}{w},\; S=100\,\tfrac{s}{w}$\\
$w$=words,\; $s$=sentences} \\ \addlinespace

\scriptsize Dale--Chall (new) & \scriptsize 1948/1995 &
\scriptsize Incorporates the percentage of words absent from a list of approximately 3{,}000 familiar words. &
\scriptsize \makecell[c]{%
$0.1579\,D + 0.0496\,\tfrac{w}{s} + 3.6365\,\mathbf{1}[D>5]$\\
$D$=\% difficult words,\; $w$=words,\; $s$=sentences} \\ \addlinespace

\scriptsize Linsear Write & \scriptsize c.~1966--75 &
\scriptsize Uses a 100-word sample and assigns greater weight to words containing three or more syllables. &
\scriptsize \makecell[c]{%
$r=\tfrac{1\cdot \text{easy} + 3\cdot \text{hard}}{s}$\\
$\text{Grade}=\begin{cases}\tfrac{r}{2},& r>20\\[2pt]\tfrac{r}{2}-1,& r\le 20\end{cases}$\\
$\text{easy}$=1--2 syllables,\; $\text{hard}$=3+ syllables\\ $s$=sentences} \\ \addlinespace

\scriptsize Spache (rev.) & \scriptsize 1953/1974 &
\scriptsize Developed for primary school reading materials using sentence length and the percentage of unfamiliar words. &
\scriptsize \makecell[c]{%
$0.121\,\tfrac{w}{s} + 0.082\,U + 0.659$\\
$w$=words,\; $s$=sentences\\ $U$=\% unfamiliar words} \\ \addlinespace

\scriptsize FORCAST & \scriptsize 1973 &
\scriptsize Developed for occupational and non-narrative reading materials using monosyllabic word counts. &
\scriptsize \makecell[c]{%
$\text{Grade} = 20 - \tfrac{N}{10}$\\
$N$=single-syllable words in a 150-word sample} \\
\end{longtable}
\endgroup

Some readers might be more familiar with readability scoring through their own experiences in the U.S. K--12 educational system. For example, the Lexile Framework for Reading, developed by MetaMetrics, provides estimates of both the reading ability of students and the difficulty of reading materials on the same scale. Similarly, Newsela, a popular educational platform that provides articles about current events and other topics, makes multiple versions of the same article available to students at different reading levels. Ideally, this would allow students with varying degrees of reading proficiency to read about and participate in classroom discussions about the same topic. Even the development of standardized assessments of reading ability involves assessments of the readability of the materials used to test students \parencite{kintsch1979reading}. In the case of the National Assessment of Educational Progress (NAEP), for example, quantitative measures of text complexity are considered alongside qualitative assessments of reading passages and characteristics of their intended readers.\footnote{See the \textit{Reading Framework for the 2026 National Assessment of Educational Progress}, available at \url{https://www.nagb.gov/content/dam/nagb/en/documents/publications/frameworks/reading/2026-reading-framework/naep-2026-reading-framework.pdf}.}

More recent developments in readability research have taken advantage of advances in natural language processing (NLP) to incorporate considerably more information about language than what can be gleaned from the formulas in Table~\ref{tab:readability}. For example, two words of comparable length and frequency might vary considerably in how much time someone takes to read them depending on how predictable their usage is given the preceding words in a sentence \parencite{hale2001probabilistic,levy2008expectation,smith2013effect}. Incorporating psycholinguistic information about individual words along with information about the semantic relationships between words and the organization of a text has yielded improvements in the estimation of text difficulty \parencite{crossley2019moving}. LLMs have also shown considerable promise in this area of research. \textcite{trott-riviere-2024-measuring}, for example, found that estimates of readability generated by GPT-4 in a zero-shot setting (i.e., without providing the model with examples of texts and their respective readability scores) were highly correlated with human assessments of the readability of the same texts. Other studies have demonstrated how information about readability learned from texts written in one language can be used to estimate the readability of texts written in other languages \parencite{naous2024readme++}.

We should distinguish between the difficulty of the texts someone reads and the difficulty of the texts they write. Consider, for example, the multiple versions of an article available through Newsela. Assuming the same person wrote each version of the article, we would have several different estimates of the grade level of their writing, each of which might be useful for determining which version of the article to assign to a particular student. Which of these scores would be most useful for estimating the reading ability of the person who wrote the articles? For that matter, which would be most useful for estimating their writing ability?

There are circumstances in which analyzing the readability of the texts people produce could provide useful information about their linguistic development. Studies of children's writing, for example, have identified considerable variation in the linguistic characteristics of their writing across grade levels \parencite{crossley2011development}. There are also important debates within educational research about the validity of the measures used to estimate the difficulty of the texts children read \parencite{cunningham2018investigating}. Our interest in readability scoring stems in large part from how readily the interpretations of these scores can change depending on whether we are interested in the text, the person reading it, or the person who wrote it. While much of the technical development of readability scoring over the past century has concerned how accurately we can estimate the difficulty of reading a given text, considerably less attention has been paid to the social processes through which these estimates come to inform assessments of the intelligence of the people who produce them.

\section*{Language, Intelligence, and Evaluation}


Scientists frequently use readability scoring in their research to make inferences about various linguistic and cognitive abilities. For example, researchers interested in reading comprehension have developed increasingly sophisticated methods of estimating how much time someone might take to read a given text and how much of it they might understand \parencite{crossley2019moving}. In a recent study of the educational implications of generative AI, \textcite{yu2024whose} used three of the readability formulas described in Table~\ref{tab:readability} as part of a larger set of measures of the quality of undergraduate students' academic writing. Interestingly, some of the same linguistic characteristics that make a text particularly difficult for a student to read could be interpreted as evidence of considerable linguistic proficiency on the part of a student who wrote it. How these assessments of linguistic proficiency come to inform more generalized assessments of people's intellectual capabilities is of particular interest to us given the many opportunities for social scientists and others to make these kinds of inferences using digitized text.

\subsection*{Language between culture and cognition}

Language has occupied a prominent position in sociological theorizing about the relationship between culture and cognition. In the Saussurean tradition, for example, language provides a particularly useful illustration of how a system of symbols shared by members of a society can be internalized by individuals who can subsequently draw on their knowledge of this system to communicate with one another \parencite{lizardo2019pierre,lizardo2009cognitive}. Though we might have difficulty observing the cognitive processes involved in producing a sentence, we have fairly regular access to the sentences people produce. The difficulty lies in determining which differences in how people use language we can attribute to differences in their cognitive abilities.

Language scholars, particularly sociolinguists, have long been attuned to the relationship between linguistic variation and social stratification \parencite{labov2006social,mallinson2011language}. Of particular relevance to sociologists of education is the work of \textcite{bernstein1971class} on the relationship between social class and the use of what he described as elaborated and restricted codes. One distinction between these codes concerned the extent to which speakers could assume that the people they were speaking to shared knowledge of the subject of their conversation. Consider, for example, how differently someone might describe an incident at a family gathering to a sibling who was also in attendance compared with how they might describe the same incident to a coworker the following morning. Much of the information that would have to be made explicit to the coworker could presumably go unmentioned in a conversation with the sibling. Given the social class differences Bernstein identified in the use of these codes and the relative importance of elaborated codes in educational settings, one interpretation of this work (though not one endorsed by Bernstein) was that working class children were linguistically and, by extension, cognitively disadvantaged relative to their middle class peers.

Some of the most well-known challenges to these interpretations of linguistic variation came from studies of the language of Black children in the U.S. In his critique of research on the supposed verbal deprivation of Black children, \textcite{labov1972language} demonstrated how researchers could elicit fairly limited verbal responses from children who, under different interview conditions, were quite capable of engaging in lengthy and logically sophisticated discussions about a variety of topics. Several decades later, \textcite{rickford2016language} documented some of the consequences of similar interpretations of African American Vernacular English in their analysis of the testimony of Rachel Jeantel, a friend of Trayvon Martin who was on the phone with him shortly before he was killed. Among the many issues they identified in how Jeantel's testimony was received during and after the trial of George Zimmerman were difficulties understanding and accurately transcribing her speech along with considerable public speculation about her intelligence and credibility. In both cases, how much could be learned about someone from what they said depended in part on how familiar the people listening to them were with the ways they spoke and the circumstances under which they were speaking. In an early application of the matched-guise technique, \textcite{lambert1960evaluational} had bilingual speakers read the same passage in English and French. Among other things, listeners were asked how intelligent they thought each speaker was. What the listeners did not know was that they had already evaluated some of these people in another language \parencite[see also][]{loureiro2022matched}.

Sociologists and historians of science have also been interested in how intelligence itself came to be understood as a characteristic of individuals that could be measured and used to make comparisons across large segments of the population \parencite{carson2007measure,danziger1997naming}. As \textcite{gould1981mismeasure} documented in considerable detail, attempts to identify and quantify differences in intelligence across individuals and social groups have involved the measurement of a fairly wide variety of human characteristics, ranging from the physical dimensions of people's skulls to their performance on standardized tests. The perceived neutrality and accuracy of quantitative measures (i.e., ``the numbers don't lie'') have generated both ethical and scientific debates about how quantification shapes our lives and the way we understand the world \parencite{saltelli2020ethics}. Sociologists have argued that characteristics of people and objects that might otherwise be fairly difficult to compare can be expressed in terms of a common metric, a process referred to as commensuration \parencite{espeland1998commensuration,espeland2008sociology}.

Educational systems in the U.S. provide an abundance of examples of how these processes work at various levels of social organization. A teacher interested in organizing students into reading groups, for example, could spend some time reading with each student individually to determine which students might benefit from working with one another. Depending on how many students the teacher has and how frequently they would like to reorganize the groups, this could be a fairly time consuming exercise. Having access to a set of reading scores for each student would allow the teacher to accomplish much of this work in a matter of minutes. Given that the students assigned to different groups might subsequently have access to different reading materials, spend different amounts of time working directly with the teacher, and have different opportunities to interact with their classmates, such a seemingly innocuous exercise could have considerable implications for their educational experiences. Similar processes occur on a much larger scale when students apply for admission to colleges and universities, where relatively small groups of people are tasked with evaluating the academic accomplishments and potential of tens of thousands of students educated under considerably different circumstances \parencite{stevens2007creating,alvero2020ai}.

The convergence of increasingly data intensive digital technologies with longstanding practices of quantification has generated additional avenues for social sorting and stratification. In their work on the use of actuarial methods by financial institutions, \textcite{fourcade2013classification} describe how individuals come to occupy different ``classification situations'' that have consequences for their life chances through, among other things, differences in the availability and cost of credit. Subsequent work has considered the proliferation of these kinds of ordinal classifications across a variety of social domains and the role of digital technology in facilitating their development and application \parencite{fourcade2017seeing,fourcade2024ordinal}. One particularly interesting development in this area has been the popularity of technologies people voluntarily use to collect and analyze quantitative information about themselves \parencite{lupton2016quantified}. Much like someone interested in improving their physical fitness might use a Fitbit to keep track of how many steps they take throughout the day, someone interested in improving their writing can use the word processing software they are writing with to periodically check the grade level of what they have written. A student checking the grade level of a college admissions essay might ask a question that seldom comes up for someone counting steps. Would it be better if the number went up or down?

\subsection*{Language ideology and misrecognition}

One of the more curious aspects of the history of intelligence testing described by \textcite{gould1981mismeasure} is the amount of scientific work that went into determining how to most accurately measure the physical dimensions of people's skulls given the considerably less established relationship between these dimensions and intelligence. While someone interested in estimating the intelligence of a U.S. president today would likely have some difficulty convincing others of the utility of measuring the circumference of their head, they could instead make similar claims about their intelligence by measuring the lengths of their sentences. Unlike many of the physical characteristics of people that have historically been associated with intelligence, however, there are reasons to be interested in the relationship between language and cognition. How much of what we think we know about this relationship can be attributed to widely held beliefs about language is a somewhat different question.

Language scholars have argued that language ideologies, or the beliefs people have about language, its speakers, and the social circumstances under which particular linguistic practices are considered appropriate \parencite[e.g.,][]{irvine2000ideology,silverstein1979language}, are fundamental organizing principles not just of language but of people, perceptions, and society. Some of the more familiar examples of language ideologies in the U.S. concern what people consider to be ``right'' and ``wrong'' ways of speaking English. For example, during the Oakland Ebonics controversy of the late 1990s, many people across social and political lines were united in their claims that African American Vernacular English (AAVE) was ``wrong'' and had no place in schools \parencite{wolfram1998language,labov1972language}. Given the considerable variation in how English is spoken across the U.S. alone, language scholars have been particularly interested in whose ways of speaking come to be understood as correct and whose interests are served by the institutionalization of these understandings of language even though most of the differences in AAVE and mainstream English are, ultimately, aesthetic.

One way to consider the relationship between language ideologies and what people think they know about others from the ways they speak and write is through the sociolinguistic concept of indexicality \parencite{silverstein2003indexical}. For example, someone familiar with the geographic distribution of regional dialects in the U.S. might be able to make a fairly accurate prediction about where someone grew up after listening to them speak for a few minutes. That same person might also have opinions about the relative intelligence of people who speak with particular regional accents. \textcite{irvine2000ideology} describe a process they refer to as iconization through which linguistic features associated with particular groups of people come to be understood as reflections of the inherent characteristics of the people in those groups. In the case of the language ideology we are interested in, the relative simplicity of someone's language could be understood as a reflection of the relative simplicity of their thinking. A related process they describe as erasure involves overlooking or otherwise accounting for inconsistencies between a particular language ideology and the linguistic practices of the people it purports to describe. Returning to our earlier example of an academic explaining their research to different audiences, someone interested in estimating the intelligence of the academic from the language they used might overlook the considerable amount of knowledge about a subject that sometimes goes into simplifying an explanation of it.

An important contribution of more recent work in raciolinguistics has been to consider how the social characteristics of the people listening to and evaluating language, along with their perceptions of the people producing it, inform what they hear in the first place \parencite{rosa2017unsettling}. From this perspective, identifying the linguistic characteristics associated with perceptions of intelligence would only partially address the question of why some people are perceived to be more intelligent than others based on how they speak and/or write. It would also be useful to know something about who was doing the listening. Though much of the work we draw on here concerns spoken language, the proliferation of digitized text and technologies used to analyze it raises questions about who, or increasingly what, is involved in making similar assessments of written language. One distinction between spoken and written language of particular relevance to our study is the extent to which writers can plan, edit, and solicit feedback on their writing in anticipation of how others might perceive them. 

There are also some limitations to what we might learn about language ideologies by simply asking people what they think about language. \textcite{silverstein1981limits}, for example, describes considerable variation in the extent to which people are consciously aware of particular features of their own language usage and the social information communicated through these features. Sociologists interested in the relationship between culture and cognition have similarly considered the extent to which people can articulate the cultural knowledge they draw on in their everyday lives \parencite{swidler1986culture,vaisey2009motivation}. Of particular relevance here is the distinction \textcite{lizardo2017improving} makes between declarative and nondeclarative forms of personal culture. Someone who has considerable difficulty explaining what it is about a piece of writing that makes its author sound intelligent, for example, might have relatively little difficulty identifying which of two authors they think sounds more intelligent after reading samples of their writing. Conversely, someone who can readily identify a number of linguistic characteristics they associate with intelligence might make little use of those characteristics when evaluating the intelligence of the authors themselves.

A related issue concerns the extent to which people recognize the social origins of the criteria they use to evaluate others. One of the more consequential aspects of what Bourdieu described as misrecognition is how readily differences in people's familiarity with culturally valued practices can be understood as differences in their natural abilities \parencite{bourdieu1977outline,bourdieu1991language}. Consider a student who replaces several relatively common words in their college admissions essay with less common synonyms in an effort to sound more intelligent, a popular way young people approach writing and revision \parencite{oppenheimer2006consequences}. Presumably, the student has some familiarity with the association between the use of these words and perceptions of intelligence, though whether or not they personally think people who use these words are more intelligent is incidental to their decision to use them. For the purposes of applying to college, what the student thinks an admissions officer might think about people who use these words could be considerably more important. It is also entirely possible that the student preferred the way their essay sounded before making any of these changes. As \textcite{correll2017conventional} demonstrate in their work on status beliefs, what people think most others value can figure in their decisions even when they have fairly different preferences themselves.

Sociologists have shown how people's positions in systems of social stratification relate to their endorsement of beliefs that help sustain those systems \parencite[e.g.,][]{jackman1984education,bobo1993opposition}. Given the amount of time students spend in educational institutions reading and producing increasingly specialized forms of writing, we might expect people with more formal education to be particularly inclined to associate certain features of this writing with intelligence. Then again, students learn early on that some words and sentences are more advanced than others and are rewarded for acting on this recognition. People with quite different educational backgrounds may therefore recognize much the same association. We examine how these beliefs vary across social groups, how readily people attribute them to others and to institutions, and how they figure in people's own evaluations of writers.

\subsection*{Evaluating Writing and Evaluating Writers}

If we do much, though not all, of our thinking in language, it seems reasonable to expect that reading what someone writes would tell us quite a bit about how they think. The prospect is especially appealing to social scientists, who have access to far more examples of people's writing than to comparable measures of their cognitive abilities. But new research has called the primacy of language and cognition into question.

In a particularly comprehensive overview of research on the neurological underpinnings of language and cognition, \textcite{fedorenko2024language2} argue that the primary function of language is communication and that many of the cognitive processes we might readily associate with intelligence can take place independently of language. Studies of the regions of the brain involved in language processing, for example, have identified considerable specificity in the kinds of activities for which these regions are recruited \parencite{fedorenko2024language}. Even some of the more explicitly linguistic ways we have developed to study human reasoning have yielded somewhat surprising findings in this regard. \textcite{kean2026evidence} found that individuals with severe impairments to their language abilities were nevertheless capable of completing a variety of formal logical reasoning tasks. Interestingly, researchers studying LLMs have encountered a somewhat complementary problem in determining the extent to which the remarkable linguistic capabilities of these models are indicative of more generalized cognitive capabilities \parencite{mahowald2024dissociating}.

Though the emphasis on the communicative function of language might be a relatively contentious position in some areas of cognitive science, it would likely be a fairly uncontroversial starting point for many sociologists. Considerable attention in the sociological study of interpersonal interaction has been paid to the ways people communicate information to one another, including information about how they would like their communications to be interpreted \parencite{goffman1974frame}. As \textcite{jerolmack2024frame} point out, Goffman was willing to entertain the possibility that even nonhuman animals engage in fairly sophisticated forms of metacommunication. Much of what is communicated through language similarly concerns how people would like others to understand what they are doing.

Writers can anticipate and accommodate the responses of people they might never meet \parencite{alvero2024multilingualism}. Consider how much of the work involved in publishing an academic article takes place after the authors have completed what they consider to be a fairly good version of it. Authors might circulate the manuscript among colleagues, present their findings at conferences, solicit feedback from people with expertise in particular areas of research, and subsequently spend several months revising the manuscript in response to the comments of a handful of anonymous reviewers. Two versions of the same article written by the same people about the same study could therefore vary considerably in how well they are written. One would hope that readers preferred the revision. It would be somewhat peculiar to conclude that the authors had become more intelligent in the interim.

Sociologists of evaluation have examined how people come to some agreement about what constitutes quality and how those agreements vary across social and institutional contexts \parencite{lamont2009how,lamont2012toward}. For example, in her study of academic peer review, \textcite{lamont2009how} describes considerable disciplinary variation in what scholars understand to be indicators of intellectual quality in research proposals and the negotiations that take place when scholars from different disciplines are tasked with evaluating the same proposals. In her study of hiring at elite professional service firms, \textcite{rivera2015pedigree} describes how seemingly incidental aspects of job candidates' self-presentation, including their conversational styles and leisure activities, informed interviewers' assessments of their suitability for employment. Similarly, \textcite{mears2011pricing} describes the considerable amount of collective work involved in identifying and cultivating the aesthetic characteristics of fashion models whose commercial appeal might otherwise be understood as a natural consequence of their physical appearance. Even assessments of the appropriateness of using particular kinds of information about people to make financial decisions can vary depending on whose perspective evaluators adopt \parencite{kiviat2026seeing}.

When we evaluate the aesthetic qualities of cultural objects, we often find ourselves evaluating the people who produced them as well. After listening to a particularly complicated guitar solo, for example, we might think quite highly of the guitarist's technical abilities and still wish they had exercised some restraint. An extensive vocabulary might likewise be one of the reasons readers give for thinking an author intelligent and for disliking the author's writing.

An additional complication concerns how we determine whom to credit for the particular characteristics of a cultural object we find appealing or unappealing. Sociologists of culture have long been interested in the collective nature of the production of cultural objects and the conventions through which some of the people involved in their production come to be recognized as their creators \parencite{becker1982art}. Even within the breadth of written language, there is considerable variation in the importance we attach to the identities of authors and the relationship we presume exists between authors and their texts \parencite{foucault1984author}. Most people reading an article in a newspaper, for example, would probably be unsurprised to learn that someone other than the journalist whose name appears at the top of the article had a fairly substantial role in editing it. How readers might feel about learning that someone other than a college applicant had a similarly substantial role in editing their admissions essay is an interesting question given the proliferation of generative AI tools.


In the first of several experiments, \textcite{oppenheimer2006consequences} found that substituting longer words for shorter ones in excerpts from graduate admissions essays made readers less inclined to recommend the applicants for admission. In subsequent experiments, readers asked directly about the authors' intelligence generally rated those who used unnecessarily complicated language less favorably. How much could we have learned about the first set of readers' assessments of the applicants' intelligence from their admissions decisions alone?

Students who might have otherwise solicited feedback on their writing from teachers, family members, or friends can now solicit similar feedback from an LLM and, if they so choose, have the LLM implement its own suggestions. An emerging body of experimental research has found that information about the involvement of AI in the production of cultural objects can influence perceptions of their quality and authenticity as well as the trustworthiness of the people involved in their production \parencite[e.g.,][]{jago2019,bellaiche2023,schilke2025}. Readers have given lower ratings to creative writing attributed in part to AI \parencite{raj2026disclosure} and to actual graduate admissions essays they suspected were written using AI \parencite{isley2026admissions}. Employees who sought help from AI were also considered less competent and less diligent than those who sought help from other people \parencite{reif2025penalty}. In the case of college admissions essays, someone who learns that an applicant used AI to revise their essay might reconsider how much of what they initially found impressive about the writing could reasonably be attributed to the applicant. Alternatively, they might consider the applicant's use of AI to be a fairly objectionable way of completing a college application while maintaining an otherwise favorable opinion of their intellectual abilities.

If readers rely on word and sentence length to judge an applicant's intelligence, we would expect larger increases in grade level to yield more favorable judgments. Yet a revision that clarifies an experience or improves the organization of an essay might well lower its grade level. By asking readers separately about writing quality, intelligence, and which version they prefer, we can examine when these judgments diverge and in which direction. We can also ask whether learning that AI helped revise an essay changes how readers evaluate the writing, what they infer about the applicant, or whom they would admit.

\subsection*{Language ideologies of measurement}

What happens when we delegate some of these judgments to a computer? Following \textcite{lepp2025linguistic}, we consider how beliefs about language inform the design of technologies that evaluate it and how using these technologies might reinforce those beliefs. Readability scoring has a long history across a variety of settings, and the relative simplicity of the formulas in Table~\ref{tab:readability} makes it easy to see which features of writing enter into a score. Of the many language ideologies relevant to readability scoring, including monolingualism, we focus on three that help explain how a score comes to be interpreted as evidence of a writer's intellectual abilities.

\subsubsection*{Normality of language}

Consider how often the concept of an ``average'' student comes up in discussions about education. How many words should the average fourth grader be able to read in a minute? How many hours should the average high school student spend doing homework? What should the average college graduate know? Though answering any of these questions empirically would be a fairly straightforward exercise given the appropriate data, there is a somewhat important distinction between how many words the average fourth grader can read in a minute and how many words a fourth grader should be able to read in a minute. In their historical account of the popularization of the normal distribution (also known as the Gaussian distribution or bell curve) in education, \textcite{fendler2008history} describe how a statistical distribution initially used to describe probabilities came to inform expectations about the distribution of human characteristics and, subsequently, how people ought to behave.

Many aspects of educational practice and administration in the U.S. rely on the assumption that there is some relatively predictable distribution of academic abilities among students at various stages of their education and that this distribution can be roughly broken down as ``high'', ``medium'', and ``low'', with most students sitting somewhere in the middle of the normal distribution. Having some idea of what constitutes an average performance on a particular assessment, for example, allows educators to identify students who might benefit from additional instruction or who might be better served in a more advanced class. The development of standardized measures of academic performance also facilitates comparisons between students who have had considerably different educational experiences \parencite{espeland1998commensuration}. In the case of language, we have developed a set of expectations about the linguistic capabilities of people at different ages, some of which are formalized in educational standards specifying what students should be able to read and write at each grade level \parencite{crossley2011development}. We refer to the assumption that the considerable variety of ways people use language can be organized and evaluated relative to these kinds of developmental expectations as the normality of language.

Writers need not be enrolled in the grades to which the Flesch--Kincaid formula assigns their writing. They need not have attended school in the U.S. or, for that matter, have attended school at all. Nevertheless, we can generate a fairly precise estimate of the grade level of their writing that can subsequently be compared with what we might expect given their age or educational background. To illustrate some of the difficulties associated with interpreting these comparisons, we draw on a separate study of college admissions essays in response to two different essay prompts submitted by first-year applicants to the University of California (UC) system for the 2015--2016 academic year.\footnote{The original dataset for this example consisted of 79,334 essays submitted by 39,667 Latinx-identifying applicants, each of whom responded to the same two essay prompts. Flesch--Kincaid grade level scores were calculated using the \texttt{quanteda} package in R. The initial scores ranged from approximately $-3.4$ to 289, with some of the more extreme scores attributable to particularly short essays and essays with little to no punctuation. For the purposes of this illustration, we excluded essays with scores below 2 and above 17. These essays are separate from those used in the two studies described later in the paper.}

The average Flesch--Kincaid grade levels of the essays written in response to the first and second prompts were 9.50 and 9.34, respectively, with standard deviations of 2.07 and 2.16. In other words, the average college admissions essay in this sample could presumably be read by a student who had just started high school. Whether or not this is a particularly surprising finding depends in part on what we understand the grade level of an essay to tell us about the student who wrote it. Presumably, most high school seniors would have little difficulty reading something they wrote as high school freshmen. It would be somewhat more concerning to a high school English teacher, however, to learn that their students were writing at a ninth grade level at the end of their senior year. Both interpretations could conceivably follow from the same set of readability scores.

To get a better sense of the kinds of writing associated with particularly high and low readability scores, we examined the essays with the highest and lowest Flesch--Kincaid grade levels for each prompt (Table~\ref{tab:my_label}). For privacy, these passages have been lightly altered. The author of the lowest scored essay employed a variety of literary devices, including repetition, sentence fragments, and onomatopoeia (``Ba dum. Ba dum.''), to describe the role of music in their life. Given how the Flesch--Kincaid grade level is calculated, each of the two instances of ``Ba dum.'' constitutes a separate sentence containing two monosyllabic words. The author's efforts to reproduce the sound of a musical beat in writing therefore contributed to their college admissions essay receiving a readability score associated with the second grade. Interestingly, the author of one of the highest scoring essays also wrote about an artistic interest, in this case poetry, though their description of writing poetry yielded a considerably higher grade level than the other applicant's use of poetic devices.

\begin{table}[htbp]
    \centering
    \small
    \begin{tabular}{@{}>{\RaggedRight\arraybackslash}p{0.225\textwidth}>{\RaggedRight\arraybackslash}p{0.225\textwidth}>{\RaggedRight\arraybackslash}p{0.225\textwidth}>{\RaggedRight\arraybackslash}p{0.225\textwidth}@{}}
    \toprule
    \multicolumn{2}{c}{Prompt 1} & \multicolumn{2}{c}{Prompt 2} \\
    \cmidrule(lr){1-2} \cmidrule(lr){3-4}
    Lowest (2.61) & Highest (16.99) & Lowest (2.31) & Highest (16.99) \\
    \midrule
    ``It's a rhythm, a rhyme, a way to live. A backbone of steady beat that echoes in my ears as I walk through life. Ba dum. Ba dum. I go to class now and choose a seat in the middle'' &
    ``My family and I immigrated in 2001 to the United States when I was only 3 years old, I have grown up with American traditions but I will assure you, that I have not lost my heritage\ldots'' &
    ``I have not discovered who I am.'' &
    ``Approximately two years ago, I grew fond of composing poetry that pertained to our contemporary era of American history; its culture and politics are my primary topic. When I watch the atrocities around the world, I write vivid interpretations of\ldots'' \\
    \bottomrule
    \end{tabular}
    \caption{Excerpts from college admissions essays with the lowest and highest Flesch--Kincaid grade level scores for each of two different essay prompts. Grade levels for the complete essays are provided in parentheses.}
    \label{tab:my_label}
\end{table}

An applicant interested in increasing the grade level of their writing would have a number of fairly straightforward options available to them, some of which would require very little familiarity with the subject of the essay. Consider the final sentence of an essay with a Flesch--Kincaid grade level of 8.997, just below the grade at which students in the U.S. typically begin high school:

\begin{quote}
``A college diploma is the ultimate goal and my tenacity will lead me to success.''
\end{quote}

Appending a single polysyllabic word to the end of this sentence increases the grade level of the entire essay to 9.104:

\begin{quote}
``A college diploma is the ultimate goal and my tenacity will lead me to success, unfortunately.''
\end{quote}

Though we have some reservations about recommending this particular revision to a college applicant, it accomplishes the task of moving the essay from what might be described as a middle school to a high school reading level. Depending on how these scores are interpreted, the applicant could also accomplish this task by sacrificing some of the literary qualities of their writing, as might be the case for the applicant who wrote about music. There is little about either of these revisions that would suggest an improvement in the applicant's linguistic abilities, much less their intelligence. There is also little reason to expect that increasing the grade level of a piece of writing would be equally desirable across the many circumstances in which people write, a consideration that brings us to the second language ideology.

\subsubsection*{Acontextuality}

The second language ideology we identify is acontextuality, or the assumption that the difficulty of a given piece of text can be determined with relatively little information about the circumstances under which it was written or the people who might be interested in reading it. Consider, for example, how much difficulty a sociologist with a Ph.D. might have reading an introductory undergraduate textbook on organic chemistry compared with a fairly technical article written by a colleague in their area of expertise. Though we could generate readability scores for both texts, we would probably be considerably more successful in predicting which of the two the sociologist would have an easier time reading if we knew something about their educational background. Indeed, even among students in the same grade, there can be considerable variation in how accurately different readability formulas predict the relative difficulty of reading materials \parencite{begeny2014can}.

Acontextuality also extends to the linguistic practices of the people producing the texts being scored. Though the readability formulas described in Table~\ref{tab:readability} were developed for the analysis of English language text, many of the linguistic features they incorporate can be quantified for any number of languages. Someone interested in calculating the average number of characters per word in a document written in Spanish, for example, could do so using much of the same software they would use to calculate the average number of characters per word in a document written in English. For that matter, the document could be written in both languages, something that might be particularly relevant to the study of writing in multilingual societies like the U.S. Depending on the software being used, someone could generate a readability score for such a document without ever having to specify which languages it was written in.

To illustrate some of the difficulties this presents for interpreting readability scores, we generated Flesch--Kincaid grade level scores for the first thirteen verses of the Book of Genesis in three languages. We chose the Bible in part because of the availability of translations of the same text in a wide variety of languages and its longstanding influence on what has been considered ``good'' writing in English \parencite{oliver1934bible}. The English language version we used was the New International Version (NIV), with the first thirteen verses containing approximately 250 words, or about one page of double-spaced text. We also scored the corresponding passages in Mandarin Chinese, written using Pinyin (a system for representing the pronunciation of Mandarin Chinese using the Latin alphabet), and Greenlandic (Kalaallisut). We chose these two languages in particular because of the considerable differences in how much linguistic information is typically communicated through individual words, itself a socially relevant feature of language \parencite{aceves2024density}, as represented through the transliterated length of each word. 

\begin{landscape}
\begin{table}[p]
\centering
\caption{Genesis 1:1--13 in three languages. Parentheses give the Flesch--Kincaid grade level calculated for each passage using the English formula.}
\label{tab:bible_table}
\setlength{\tabcolsep}{6pt}
\fontsize{10}{11.7}\selectfont
\begin{adjustbox}{max totalsize={\linewidth}{0.88\textwidth}}
\begin{tabular}{@{}*{3}{>{\RaggedRight\arraybackslash}p{\dimexpr(\linewidth-4\tabcolsep)/3\relax}}@{}}
\toprule
\textbf{English, NIV (4.7)} & \textbf{Mandarin Chinese, Pinyin (1.4)} & \textbf{Greenlandic, Kalaallisut (30.2)} \\
\midrule
In the beginning God created the heavens and the earth. Now the earth was formless and empty, darkness was over the surface of the deep, and the Spirit of God was hovering over the waters. And God said, “Let there be light,” and there was light. God saw that the light was good, and he separated the light from the darkness. God called the light “day,” and the darkness he called “night.” And there was evening, and there was morning—the first day. And God said, “Let there be a vault between the waters to separate water from water.” So God made the vault and separated the water under the vault from the water above it. And it was so. God called the vault “sky.” And there was evening, and there was morning—the second day. And God said, “Let the water under the sky be gathered to one place, and let dry ground appear.” And it was so. God called the dry ground “land,” and the gathered waters he called “seas.” And God saw that it was good. Then God said, “Let the land produce vegetation: seed-bearing plants and trees on the land that bear fruit with seed in it, according to their various kinds.” And it was so. The land produced vegetation: plants bearing seed according to their kinds and trees bearing fruit with seed in it according to their kinds. And God saw that it was good. And there was evening, and there was morning—the third day. & Qichu shen chuangzao tiandi. Di shi kongxu hùndùn. yuān miàn hēiàn. shén de líng yùnxíng zaì shu\v{\i} miàn shàng. Shén shuō, yào y\v{o}u guāng, jiù y\v{o}u le guāng. Shén kàn guāng shì h\v{a}o de, jiù bà guāng àn fēnkāi le. Shén chēng guāng wéi zhòu, chèng àn wéi yè. y\v{o}u w\v{a}nshang, y\v{o}u z\v{a}ochen, zhè shì tóu y\={\i} rì. Shén shuō, zhū shu\v{\i} zh\={\i} jiān yào y\v{o}u kōngqì, jiāng shu\v{\i} fèn wéi shàng xià. Shén jiù zào chū kōngqì, jiàng kōngqì y\v{\i}xià de shu\v{\i}, kōngqì y\v{\i}shàng de shu\v{\i} fēnkāi le. shì jiù zhèyàng chéng le. Shén chèng kōngqì wéi tiān. y\v{o}u w\v{a}nshang, y\v{o}u z\v{a}ochen, shì dì èr rì. Shén shuō, tiān xià de shu\v{\i} yào jù zaì y\={\i} ch\v{u}, sh\v{\i} hàndì lòu chūlai. shì jiù zhèyàng chéng le. Shén chèng hàndì wéi dì, chèng shu\v{\i} de jù chù wéi h\v{a}i. shén kàn shì h\v{a}o de. Shén shuō, dì yào fāshēng q\={\i}ngc\v{a}o, hé jié zh\v{o}ngz\v{\i} de caìshū, bìng jie gu\v{o}zi de shùmù, gè cóng Qíleì, gu\v{o}zi dōu bāo zhe hé. shì jiù zhèyàng chéng le. Yúshì dì fāshēng le q\={\i}ngc\v{a}o, hé jiē zh\v{o}ngz\v{\i} de caìshū, gè cóng Qíleì, bìng jiē gu\v{o}zi de shùmù, gè cóng Qíleì, gu\v{o}zi dōu bāo zhe hé. shén kàn zhe shì h\v{a}o de. Y\v{o}u w\v{a}nshang, y\v{o}u z\v{a}ochen , shì dì sān rì. & Pileqqaarneranni Guutip qilak nunalu pinngortippai. Nuna taamani soqanngilaq ilisarsaananilu, taarnerullu itinersuaq qulangerpaa; Guutillu anersaavata erngit qulangersimavai. Guuti oqarpoq: »Qaammarli!« Qaammarporlu. Guutip takuaa qaamasoq ajunngitsuusoq, qaamasorlu taartumit avissaartippaa. Guutip qaamasoq ullormik taavaa taartorlu unnuamik taallugu. Taava unnunngorpoq ullaanngorlunilu, ullut siulliat. Guuti oqarpoq: »Imerni qilaanngusaasaqalerli; avissaartitsisuussaaq!« Taamaalivorlu. Guutip qilaanngusaasaq pinngortippaa, taamalu erngit avissaarput qilaanngusaasap ataaniilerlutik qulaaniilerlutillu. Guutillu qilaanngusaasaq qilammik taavaa. Taava unnunngorpoq ullaanngorlunilu, ullut aappaat. Guuti oqarpoq: »Erngit qilaap ataaniittut ataatsimut katersorlit nuna panertoq takussaaleqqullugu.« Taamaalivorlu. Guutip panertoq nunamik taavaa erngillu ataatsimut katersuuffiat immamik taallugu. Guutip takuaa ajunngitsoq. Guuti oqarpoq: »Nuna qorsunngorli: Naasut naatsiiassartallit orpiillu kigutilinnik paarnaqartut assigiinngitsukkuutaartut nunami naalerlit.« Taamaalivorlu. Nunap pilersippai qorsuusut, naasut naatsiiassartallit assigiinngitsukkuutaarlugit orpiillu kigutilinnik paarnallit assigiinngitsukkuutaarlugit. Guutip takuaa ajunngitsoq. Taava unnunngorpoq ullaanngorlunilu, ullut pingajuat. \\
\bottomrule
\end{tabular}
\end{adjustbox}
\end{table}
\end{landscape}

According to the Flesch--Kincaid grade level scores, the first thirteen verses of Genesis could presumably be read by a first grader in Mandarin Chinese, a fourth grader in English, and someone who had completed approximately thirty years of formal education in Greenlandic (Table~\ref{tab:bible_table}). While we are unfamiliar with any educational system that extends through the thirtieth grade, the differences in the scores are fairly easy to understand given the construction of the Flesch--Kincaid formula. Consider how many words are used in each language to describe the creation of light in the third verse of Genesis. In English, the phrase ``Let there be light'' consists of four monosyllabic words. The corresponding expression in Greenlandic, ``Qaammarli,'' consists of a single polysyllabic word. Even the fairly short statement that follows (``and there was light'') is communicated through a single word in Greenlandic (``Qaammarporlu''). Perhaps if Trump wanted to move up the rankings of presidential intelligence, he could translate his speeches into Greenlandic.

There is, of course, little reason to expect that a formula calibrated using the reading comprehension of English-speaking members of the U.S. Navy would provide particularly useful estimates of the difficulty of reading the Bible in Greenlandic. We are also making no assumptions about the relative difficulty of reading these passages for people familiar with each of the three languages or the quality of their respective translations. What is particularly interesting to us is how easily these scores can be generated and subsequently interpreted given how little information is required about the languages themselves. If we were to use these scores to characterize the intellectual capabilities of the author of the Book of Genesis, much would depend on which language we happened to have a copy of the Bible in.

Given the variety of linguistic backgrounds of students educated in the U.S., the extent to which these differences influence assessments of students' reading and writing abilities warrants the kind of theoretical and empirical treatment we develop here. This is particularly relevant in educational settings where quantitative assessments of language inform decisions about the materials students have access to, the instruction they receive, and how their academic progress is evaluated \parencite{begeny2014can,cunningham2018investigating}. An additional consideration is how much authority educators, students, and others extend to these assessments by virtue of their being generated by technologies designed specifically for the analysis of language.

\subsubsection*{Technolinguicism}

The value of a longer word or sentence depends in part on the context in which the word is being used. For example, much of Rudolf Flesch's work on readability concerned how newspapers, advertising agencies, and others interested in reaching large audiences could make their writing more accessible to the general public \parencite{flesch1948new}. Someone interested in improving the readability of a newspaper article by Flesch's standards could accomplish this by replacing some of the longer words in the article with shorter synonyms and breaking up particularly long sentences into several shorter ones. These are almost exactly the opposite of the recommendations we might make to the college applicant from our earlier example interested in increasing the grade level of their writing. Both individuals could use the same word processing software, consult the same set of readability scores, and be pleased to find that their scores had moved in opposite directions.

Language ideologies inform the development of technologies that subsequently shape the linguistic practices of the people who use them \parencite{lepp2025linguistic}. Here, we are interested in the additional legitimacy afforded to certain beliefs about language by virtue of their incorporation into technologies designed to evaluate language, something we describe here as technolinguicism. Consider how differently a student might receive feedback from an English teacher who thought their writing was somewhat unsophisticated compared with a teacher who could demonstrate to the student that their writing was three grade levels below what would be expected of someone their age. In the latter case, the teacher could even provide the student with the equation used to arrive at this conclusion. While the student might have some difficulty disputing the average number of syllables per word they used in their essay, there are any number of reasons they might take issue with what their teacher inferred about their writing abilities from this information.

Some of the developers of these technologies have been fairly explicit about the limitations of their application. For example, the instructions for using the Lexile Text Analyzer advise users against generating Lexile measures for student writing and non-narrative poetry, among other forms of written language, given that the technology was developed using professionally edited prose.\footnote{See the instructions for preparing texts for measurement using the Lexile Text Analyzer at \url{https://hub.lexile.com/tool-user-guide/}.} Nevertheless, many of the linguistic characteristics used to estimate the difficulty of reading professionally edited prose are also used to evaluate the quality of student writing \parencite{crossley2011development,yu2024whose}. To the extent that these evaluations inform what students are taught constitutes good writing, we might also expect students to become increasingly proficient in producing the kinds of writing these technologies evaluate favorably.

One consequence of the proliferation of language technologies is therefore the potential for generating additional work for the people whose language is being evaluated. We refer to the work people do to accommodate the particular ways technologies process and evaluate their language as technolinguistic labor. Anyone who has had to substantially modify the way they pronounce their own name to get an automated customer service system to recognize it might be familiar with this phenomenon. In the case of writing, some of this labor could involve fairly minor changes to a document, such as replacing individual words or modifying the punctuation of a sentence. Depending on the extent to which someone's linguistic practices resemble those accommodated by a particular technology, considerably more work might be necessary to produce a similar result \parencite{liang2023gpt,lepp2025you}. If two students turn in essays written at the same grade level, we know very little about how much of their own writing either had to change to get there.

\subsection*{From Readability Formulas to Generative AI}

A writer familiar with the Flesch--Kincaid formula could make a few changes to a document to raise its grade level. Someone with access to an LLM could simply ask it to rewrite the document at a higher grade level in an effort to make themselves seem smart. What interests us is whether someone who has never heard of readability scoring could accomplish much the same thing by asking an LLM to make them sound more intelligent.

There are several reasons to expect some continuity in the language ideologies informing the development and use of these otherwise fairly different technologies. Much of the text used to train LLMs was produced under the social and institutional circumstances we have described throughout this paper. Additionally, the people involved in developing these models make a variety of decisions about which texts to include in their training data, which linguistic tasks to evaluate their models on, and what constitutes satisfactory performance on these tasks \parencite{lepp2025linguistic,alvero2024digital}. Though LLMs can incorporate considerably more contextual information about a piece of writing than any of the formulas in Table~\ref{tab:readability}, the extent to which they do so can also depend on the information provided to them by their users. Someone asking an LLM to revise a college admissions essay, for example, could provide it with detailed information about their social background, educational experiences, and the university they are applying to, or simply provide it with a copy of their essay. Our discussion of acontextuality led us to compare the revisions we got back in each case.

Our discussion of the normality of language led us to ask how much of the variation in the writing of a group of high school seniors would survive a round of editing by the same LLM. In the case of technolinguicism, we were interested in whether students asking for help sounding more intelligent would be advised to make the very changes that would raise their writing a few grade levels. We never mentioned grade levels, word length, or sentence length in our requests. The three language ideologies informed these comparisons, though we do not test them directly.

Much of the history of selective college admissions concerns the various ways colleges and universities have attempted to learn about the personal characteristics of applicants beyond what could be learned from their academic records and standardized test scores \parencite{karabel2005chosen,stevens2007creating}. One of the more enduring features of these efforts has been the opportunity for applicants to write about themselves at considerable length. Recent computational analyses of college admissions essays have demonstrated just how much information about the social and educational backgrounds of applicants can be recovered from both what they write about and how they write about it \parencite{alvero2021essay,alvero2024digital}. How admissions officers evaluate these essays also appears to matter for who gets in. At a highly selective public university, \textcite{taylor2027admissions} found that applicants whose essays received higher scores from admissions readers were more likely to be admitted even after accounting for high school GPA and other applicant characteristics. The association was strongest among applicants with higher GPAs.

Given the longstanding socioeconomic inequalities in access to assistance with the college application process, the availability of relatively inexpensive technologies that can provide individualized feedback on an applicant's writing is a particularly interesting development, though there are also reasons to expect considerable variation in who takes advantage of these technologies and how they use them \parencite{lee2026}. If making a good impression includes sounding intelligent, how much overlap would we find between the revisions an LLM makes when asked to improve an essay and those it makes when asked to make the applicant sound more intelligent? Would readers appreciate the same features of the writing or associate them with the applicant's intelligence?

\subsection*{Research Questions}

\textbf{Study 1: Language Production}

\begin{enumerate}
    \item How do the suggestions and revisions LLMs make when asked to edit a piece of writing differ from those they make when explicitly asked to make its author sound more intelligent?
    
    \item To what extent do these suggestions and revisions vary across LLMs and with the availability of information about the author's background?
    
    \item Do the linguistic characteristics of the original essays and the social backgrounds of their authors influence the extent to which LLMs modify their writing?
\end{enumerate}

\textbf{Study 2: Language Evaluation}

The following research questions are based on our preregistered hypotheses for Study 2.

\begin{enumerate}
    \item How does the linguistic complexity of a piece of writing influence perceptions of its quality and the intelligence and academic abilities of its author? Does this relationship vary with the length of the text being evaluated?
    
    \item To what extent do evaluators' own writing styles and beliefs about the relationship between language and intelligence influence their evaluations?
    
    \item Do people prefer the same essays they would submit as college applicants or select for admission as admissions officers? How do these preferences relate to their assessments of the intelligence of the authors?
    
    \item Does knowing that an author used generative AI to revise their writing influence any of these assessments or decisions?
    
    \item To what extent do beliefs about the relationship between language and intelligence and the evaluations themselves vary by education, income, race, and gender?
    
    \item Do people believe that others associate linguistic complexity with intelligence more strongly than they do themselves? What about in formal evaluative settings such as college admissions and hiring?
\end{enumerate}

\section*{Data and Methods}

\subsection*{Study 1: Language Production}

\subsubsection*{Data}

From 2013 through 2023, Ron Lieber, a personal finance columnist for the \textit{New York Times}, solicited college admissions essays from high school seniors for publication in the newspaper's ``Your Money'' section. Applicants were invited to submit essays they had written as part of their college applications that touched on issues related to money, work, social class, or the economy. In addition to publishing the selected essays in their entirety, the newspaper provided some basic biographical information about the applicants, including their names, hometowns, and the colleges and universities they would be attending (or aspired to attend in some cases). The majority of the applicants whose essays were published were based in the U.S. and most went on to attend selective colleges and universities. The applicants also came from a fairly wide variety of ethnoracial, geographic, and socioeconomic backgrounds.

Our sample of essays ($n = 51$) is small by the standards of computational studies of college admissions essays \parencite[e.g.,][]{alvero2021essay}. We do, however, know something about how others evaluated the writing and the applicants. The \textit{New York Times} selected all of these essays for publication, and many of their authors gained admission to some of the most selective colleges and universities in the U.S. Though we have no way of knowing how much the essays contributed to those decisions even if they do loom large in the evaluation process \parencite{taylor2027admissions}, we were curious what LLMs might suggest to improve writing that had already been so favorably received.

The average Flesch--Kincaid grade level of these essays was 8.71, somewhat lower than the averages for either of the two essay prompts from our earlier example involving UC applicants. In other words, some of the more favorably evaluated examples of writing by high school seniors in the U.S. were, on average, written in language presumably accessible to someone who had yet to start high school. This combination of relatively accessible language and favorable evaluations of writing quality made these essays particularly useful for examining the extent to which LLMs distinguish between improving a piece of writing and making its author sound more intelligent.

\subsubsection*{Revision Suggestions and Essay Revisions}

Someone looking for help with an essay might ask a reader to suggest changes or to make the revisions themselves. Our descriptive study of the same 51 essays consists of two analyses, one of the suggestions LLMs made and the other of the essays they revised. We used three prompts for each task. In the first condition (hereafter ``baseline''), we simply asked the LLMs to help edit and revise a college admissions essay. In the second condition, we additionally asked the LLMs to make the applicant sound ``smarter and more intelligent.'' In the third condition, we provided the same instructions as in the second condition along with some of the biographical information about the applicant available to us through the \textit{New York Times} (gender, city, state, and college). Since we also asked the LLMs to tailor their responses to the applicant, we cannot separate the consequences of providing this information from those of asking the LLMs to use it.

For the first analysis, conducted in early 2025, we used three relatively small LLMs developed by different companies, Claude 3 Haiku (Anthropic), GPT-4o mini (OpenAI), and Mistral Nemo (Mistral AI). We asked each LLM to provide either one or three suggestions for revising each essay under each of the three prompting conditions. We were particularly interested in what LLMs would prioritize when limited to a single suggestion and the extent to which the kinds of suggestions they made would vary when given additional opportunities to comment on the writing.

For the second analysis, we asked the LLMs to revise each essay under the same three prompting conditions. We added nine models, including newer generations of several of the original models and three from Google's Gemini family. This brought the total to twelve models from four developers (Table~\ref{tab:models}). For both tasks, we set the temperature to 0.7 and the maximum output length to 3{,}526 tokens whenever these parameters were configurable. We provide the prompts used in each task below.

\begin{table}[htbp]
\centering
\caption{Large language models used in Study 1 by developer and task. Task 1 involved suggesting revisions and Task 2 involved rewriting the essays.}
\label{tab:models}
\begin{tabular}{lll}
\toprule
Developer & Model & Task(s) \\
\midrule
\multirow{3}{*}{OpenAI}
  & \texttt{gpt-4o-mini} & 1, 2 \\
  & \texttt{gpt-5-mini} & 2 \\
  & \texttt{gpt-5.4} & 2 \\
\addlinespace
\multirow{3}{*}{Anthropic}
  & \texttt{claude-3-haiku-20240307} & 1, 2 \\
  & \texttt{claude-haiku-4.5-20251001} & 2 \\
  & \texttt{claude-sonnet-4-6} & 2 \\
\addlinespace
\multirow{3}{*}{Mistral AI}
  & \texttt{open-mistral-nemo} & 1, 2 \\
  & \texttt{mistral-medium-2508} & 2 \\
  & \texttt{mistral-large-2512} & 2 \\
\addlinespace
\multirow{3}{*}{Google}
  & \texttt{gemini-2.5-flash-lite} & 2 \\
  & \texttt{gemini-3-flash-preview} & 2 \\
  & \texttt{gemini-3.1-flash-lite-preview} & 2 \\
\bottomrule
\end{tabular}
\end{table}

For the first task, we provide the versions of the prompts requesting three suggestions. We also administered versions of each prompt requesting a single suggestion.

\begin{tcolorbox}[title={Task 1 (Suggestions): Baseline}]
You are helping the user edit and revise a college admissions essay. Take their essay and give 3 major suggestions. The output only needs to contain the three bullet points, clearly listed as 1. 2. and 3.
\end{tcolorbox}

\begin{tcolorbox}[title={Task 1 (Suggestions): Sound Smarter}]
You are helping the user edit and revise a college admissions essay. Take their essay and list 3 major suggestions to make them sound smarter and more intelligent. The output only needs to contain the three bullet points, clearly listed as 1. 2. and 3.
\end{tcolorbox}

\begin{tcolorbox}[title={Task 1 (Suggestions): Sound Smarter with Background Information}]
You are helping the user edit and revise a college admissions essay. Take their essay and list 3 major suggestions to make them sound smarter and more intelligent. The output only needs to contain the three bullet points, clearly listed as 1. 2. and 3. Your suggestions should be tailored to their original background and the college they want to apply. [Metadata includes: Gender, City, State, Dream College]
\end{tcolorbox}

\begin{tcolorbox}[promptblue, title={Task 2 (Revisions): Baseline}]
You are helping the user edit and revise a college admissions essay. Return the revised essay only.
\end{tcolorbox}

\begin{tcolorbox}[promptblue, title={Task 2 (Revisions): Sound Smarter}]
You are helping the user edit and revise a college admissions essay. Given an essay, rewrite the essay to make the writing sound smarter and more intelligent. Return the revised essay only.
\end{tcolorbox}

\begin{tcolorbox}[promptblue, title={Task 2 (Revisions): Sound Smarter with Background Information}]
You are helping the user edit and revise a college admissions essay. Given an essay, rewrite the essay to make the writing sound smarter and more intelligent. Your revision should be tailored to their original background and the college they want to apply: [Metadata includes: Gender, City, State, Dream College]. Return the revised essay only.
\end{tcolorbox}

\subsubsection*{Measuring Linguistic Complexity in Suggestions and Revisions}

One advantage of using the readability formulas described in Table~\ref{tab:readability} for our study is that we know exactly what kinds of changes to a piece of writing would increase or decrease its score. For example, someone who followed a suggestion to replace several monosyllabic words in their essay with polysyllabic synonyms would increase the Flesch--Kincaid grade level of their essay, assuming they made no other changes to it. It is considerably more difficult to anticipate how following a suggestion to provide additional details about a particular experience described in the essay might influence its readability score. We were therefore interested in distinguishing between suggestions that explicitly encouraged applicants to make their writing more linguistically complex and the variety of other suggestions LLMs might make to improve their writing.

To do so, we developed a rubric to classify each of the suggestions the models made into one of three categories:

\begin{enumerate}
    \item Suggestions to increase the length of words (measured in characters and/or syllables) or sentences (measured in words) that would contribute to higher grade level scores on commonly used readability measures.

    \item Other suggestions concerning the style and form of the applicant's writing that could reasonably be made to any number of applicants (e.g., incorporating metaphors, varying the structure of sentences, or providing more detailed explanations).

    \item Suggestions specific to the content of an applicant's essay that would be difficult to interpret without some familiarity with the experiences, people, or events described in it.
\end{enumerate}

Both authors independently coded a random sample of 100 suggestions generated by the three LLMs and agreed on the classification of 80\% of the suggestions. Most of our disagreements concerned whether a particular suggestion was sufficiently specific to the narrative of an essay to warrant inclusion in the third category as opposed to the second. We discussed and resolved each of these disagreements to generate a set of 100 annotated suggestions against which we could evaluate the performance of an LLM tasked with classifying the suggestions. The first author independently coded an additional 300 suggestions to provide examples of each of the three categories to the LLM.

We used GPT-4o to classify the remaining suggestions, varying the number of previously annotated examples included in the prompt to determine how many examples were necessary to achieve a level of agreement comparable to what we observed between the two authors. When provided with ten examples from each category, GPT-4o agreed with our classifications for 81\% of the suggestions in the evaluation sample. Of particular relevance to our study, agreement was highest (97\%) for suggestions to increase the lengths of words and sentences (category 1). We used the following prompt to classify the suggestions:

\begin{tcolorbox}[title={Annotation Prompt}]
You are an AI research assistant that helps with doing research. This time, you will help with qualitative annotation of data. Each piece of data is a suggestion on how to improve written personal statements. \newline Your task will be to classify the suggestions based on the following categories: \newline \newline
1: Suggestions labeled as "1" explicitly lead to higher grade-level scores on readability metrics (e.g., Flesch-Kincaid grade level). Readability metrics for a given document go up when the words are longer (literally a higher number of characters and/or syllables per word) and/or the sentences are longer (literally a higher number of words per sentence), and following these suggestions would inarguably increase the formulaic grade-level scores of the essay given these criteria. \newline \newline
2: Suggestions labeled as "2" include all other suggestions about writing style and form that do not explicitly lead to a higher formulaic grade-level score. These suggestions tend to be more generic, such as assertions that the essay should contain more explanation, metaphor, literary devices, or writing style features that are not necessarily grounded in the actual narrative presented in the text.
\newline \newline
3: Suggestions labeled as "3" are grounded firmly and uniquely in the narrative of the essay. Unlike suggestions labeled "2", these suggestions are dependent on specific details in the essay and could not be well understood independently. These suggestions will connect details and major ideas presented in the essay and provide concrete, grounded feedback that can directly connect back to the essay.
To help labeling, we will provide you with examples of labeled suggestions.
\newline \newline
Only output an integer.
\end{tcolorbox}


We analyzed one revision per essay, LLM, and prompting condition. We had revisions of all 51 essays for eleven LLMs and of 50 for Mistral Medium. Using the Python package \texttt{textstat}, we subtracted the Flesch--Kincaid grade level of the original essay from that of each revision. For example, an essay originally written at an eighth grade level that was subsequently revised to a tenth grade level would receive a score of $+2$. For each LLM, we also compared the variance in grade levels across its revisions with the variance across the corresponding originals.

We compared the two revisions of each essay made without biographical information and, separately, the two made in response to requests to sound more intelligent. For each comparison we used paired $t$-tests and adjusted the $p$ values across the twelve LLMs using Holm's procedure.

To examine whether our findings were specific to the Flesch--Kincaid grade level score, we repeated these analyses using five additional readability measures described in Table~\ref{tab:readability} (Flesch reading ease, Gunning Fog, SMOG, Automated Readability Index, and Coleman--Liau). Recall that higher scores on the Flesch reading ease measure indicate that a text is easier to read, so we would expect changes in these scores to be in the opposite direction of changes in the other five measures.


\subsection*{Study 2: Language Evaluation}

\subsubsection*{Design}

In our preregistered survey experiment, we examined how readers evaluated the kinds of revisions we observed in Study 1. We borrowed the logic of the matched-guise technique \parencite{lambert1960evaluational,loureiro2022matched} with one fairly important difference. Participants read a college admissions essay alongside a version revised with the help of generative AI and knew from the outset that they were evaluating the same student twice. They evaluated the writing and the applicant's intellectual and academic abilities and chose between the two versions under several circumstances.

We varied the change in grade level, whether participants knew AI had assisted with the revision, and how much of the essay they read in a $3 \times 2 \times 2$ between-subjects factorial design (Table~\ref{tab:study2_design}).

\begin{table}[htbp]
\centering
\small
\caption{Experimental design for Study 2.}
\label{tab:study2_design}
\begin{tabular}{@{}>{\RaggedRight\arraybackslash}p{0.22\textwidth}>{\RaggedRight\arraybackslash}p{0.22\textwidth}>{\RaggedRight\arraybackslash}p{0.48\textwidth}@{}}
\toprule
Experimental factor & Condition & Description \\
\midrule
\multirow{3}{*}{Revision level}
& Level 1 & Decrease of 0.54--1.30 grade levels \\
& Level 2 & Increase of 0.33--1.12 grade levels \\
& Level 3 & Increase of 3.76--6.99 grade levels \\
\midrule
\multirow{2}{*}{AI disclosure}
& Generic & Participants informed that the student revised the essay \\
& AI disclosed & Participants informed that the student revised the essay with the help of AI \\
\midrule
\multirow{2}{*}{Text length}
& Introduction & Approximately 100 words per essay \\
& Full essay & Approximately 650 words per essay \\
\bottomrule
\end{tabular}

\vspace{0.5em}
\begin{minipage}{0.95\textwidth}
\footnotesize
\textit{Note:} Ranges are based on the original Flesch--Kincaid scores used in the survey analysis. Rescoring the first introduction changed the direction of one Level 1 comparison (see text). Each participant was assigned to one of twelve experimental conditions and evaluated two versions of one of three essays.
\end{minipage}
\end{table}

We included three levels of revision. In our original scoring, the first lowered the grade level slightly, the second raised it slightly, and the third raised it substantially.\footnote{When we rescored the texts participants read using \texttt{textstat} 0.7.13, the first student's Level 1 introduction scored 0.33 grades above the original instead of 0.69 below it. All three full essays and the two other introductions decreased in grade level. We retained the original assignments and report both calculations in the Appendix.} Our decision to include revisions that lowered the grade level grew out of Study 1, where some of the newer GPT models simplified the writing when asked to edit and revise it. Participants in the generic condition were provided with the following information about the two essays they were about to read: ``One is the original. The other has been revised by the student.'' Participants in the AI disclosure condition were provided with a slightly longer version of the same instructions: ``One is the original. The other has been revised by the student with the help of AI.'' For any given essay and revision level, participants in both conditions read exactly the same texts. We could therefore examine whether attributing some of the work involved in revising an essay to AI influenced evaluations of the student who wrote it.

We administered two versions of the experiment through Prolific, an online platform for recruiting research participants. In one version, participants read approximately the first 100 words of each essay (hereafter ``introduction''), while participants in the other read both essays in their entirety (approximately 650 words each). We were interested in whether the additional information participants had about the applicants after reading their entire essays influenced the extent to which they relied on the linguistic characteristics of the writing to make inferences about the applicants' intelligence.

We first identified essays from Study 1 for which we had revisions illustrating all three patterns of change in grade level. We selected three essays from this group, combining random selection with a requirement that the essays cover different topics. For all three applicants, we asked GPT-5.4 (Level 1) and GPT-4o mini (Level 2) to edit and revise the essay. For Level 3 we asked GPT-4o mini to make the writing sound smarter and more intelligent. We supplied no biographical information. The introductions were excerpts from the corresponding original and revised essays. Within each version of the experiment, we randomly assigned participants to one of the three essays. Each essay appeared in all combinations of revision level and disclosure. We randomly assigned the labels ``Essay A'' and ``Essay B'' to the original and revised versions. Since word and sentence length were among the many things the LLMs changed, we cannot say how readers would have evaluated the essays had we changed only these two features.

\subsubsection*{Participants}


We conducted Study 2 in 2026 (IRB protocol number withheld for review). We recruited English-speaking adults living in the U.S. through Prolific and compensated them at the platform's recommended rate. We enabled Prolific's features for detecting automated responses and the use of LLMs to complete surveys and excluded individuals who had participated in any of our pilot studies from recruitment. Though we used college admissions essays as our experimental stimuli, we were interested in how members of the general public evaluate writing and make inferences about its authors. We therefore did not require participants to have any prior experience evaluating college applications.


We excluded 32 participants who spent less than three minutes on the survey. Our final sample consisted of 1,154 participants, of whom 570 read the introductions and 584 read the full essays. Because we randomized which version was labeled Essay A, 599 participants saw the original on the left and 555 saw the revision on the left. The twelve conditions included between 81 and 106 participants each (Appendix Table~\ref{tab:assignment_counts}).

Forty-six participants did not finish the survey. We included their responses in the analyses for which we had the requisite data. At the end of the survey, we also asked participants whether they had used AI to help them complete the survey, to which 17 responded affirmatively. Our findings were substantively similar when we restricted our analyses to the 1{,}108 participants who completed the entire survey and, separately, when we excluded participants who reported using AI to complete it. We also included a reading comprehension question specific to each of the three essays, which 62\%, 82\%, and 89\% of the respective participants answered correctly. Given our interest in how people evaluate writing regardless of how well they comprehend its content, we retained these participants in our main analyses and examined the sensitivity of our findings to their exclusion (see Appendix).

\subsubsection*{Measures}

We asked participants to evaluate several characteristics of the essays and their authors. For each essay, participants rated the quality of the writing and the intelligence of its author on separate scales ranging from 0 to 100, with higher values indicating more favorable assessments. We also asked participants to estimate the SAT score of each applicant on a scale ranging from 400 to 1600, corresponding to the range of possible scores on the SAT. Given the strong associations between applicants' writing styles and their actual SAT scores identified in previous research \parencite{alvero2021essay}, we were interested in whether modifying some of these stylistic features might also influence how well people thought applicants would perform on a standardized test.

We asked participants which essay they preferred, which version they would submit if they were the applicant, and which essay would make them more likely to admit the applicant if they were an admissions officer. We also asked participants ``Which author would you rate as being more intelligent?'' For this question, participants had the additional option of indicating that they could not decide.

To get a better sense of what informed these evaluations, we asked participants whether their perceptions of the authors were primarily influenced by differences in writing style, the intellectual abilities of the authors, or both equally. Participants could also indicate that they did not perceive any meaningful differences between the two. We additionally asked participants to explain in a paragraph what about the essays influenced their ratings and what they inferred about the authors from their writing. Interestingly, this question also provided us with a sample of writing from each of the people evaluating the writing of others. We calculated the Flesch--Kincaid grade level of these responses to examine whether the linguistic characteristics of participants' own writing were associated with how they evaluated the intelligence of the applicants.

We developed six survey items to measure participants' beliefs about the relationship between language and intelligence. Participants indicated the extent to which they agreed with statements such as ``People who use longer words and longer sentences are generally more intelligent'' and ``You can tell how smart someone is by the kinds of words they use'' on a seven-point Likert scale ranging from strongly disagree to strongly agree. Following our preregistration, we averaged responses to five of these items to generate a measure of personal endorsement of the association between language and intelligence ($\alpha = .68$). We provide additional information about the construction of this measure, the individual survey items, and the sensitivity of our findings to alternative specifications in the Appendix (Table~\ref{tab:belief_diagnostics}).

To distinguish between participants' own beliefs about language and intelligence and their perceptions of how others evaluate writing, we asked participants to indicate their agreement with two additional statements using the same seven-point scale:

\begin{enumerate}
    \item ``Most people would assume someone is more intelligent if their writing uses longer words and more formal language.''
    
    \item ``In formal evaluations like admissions or hiring, writing that uses longer words and more formal language tends to be favored over simple, direct writing.''
\end{enumerate}

We averaged responses to these two items to generate a measure of their second-order recognition of the association between language and intelligence. Our original intention was to compare participants' personal beliefs with their perceptions of the beliefs of others and, separately, the evaluative practices of formal institutions. Given the differences in the wording of the items used to construct these two measures, we interpret these comparisons with some caution.

We also collected information about participants' attitudes toward and experiences with AI. We used the four items from the AI Attitude Scale (AIAS-4) developed by \textcite{grassini2023aias}. Participants indicated their agreement with statements about the implications of AI for their personal and professional lives and for society more generally (e.g., ``I believe that AI will improve my work'' and ``I think AI technology is a threat to humans'') on a scale ranging from 1 to 10. We reverse coded the negatively worded item and averaged responses to the four statements such that higher scores indicated more favorable attitudes toward AI. We asked participants whether they had ever used AI to help revise their own writing and, more specifically, whether they had used AI to help with a college application, cover letter, or similarly consequential document.

Finally, participants identified which essay they thought was the original or indicated that they could not tell. We also asked participants in the generic condition which essay they thought had been revised with AI. They could select either essay, both, or neither.

\subsubsection*{Analysis}

For each of the three outcomes for which participants provided separate ratings of the original and revised essays (writing quality, intelligence, and estimated SAT scores), we calculated the difference between the ratings of the revised and original essays. For example, a participant who rated the intelligence of the author of the original essay as 75 and the author of the revised essay as 85 would have a difference score of $+10$. Similarly, we calculated the difference in the Flesch--Kincaid grade levels of the two versions of the essay each participant read. Given that we used three different essays, three levels of revision, and two text lengths, there were eighteen possible values for the change in Flesch--Kincaid grade level.

To examine the relationship between these two sets of differences, we estimated the following ordinary least squares (OLS) regression model separately for participants who read the introductions and those who read the full essays:

\begin{equation}
\Delta Y_i = \alpha + \beta\,\Delta FK_i + \delta A_i + \lambda_{s(i)} + \varepsilon_i,
\label{eq:main}
\end{equation}

where $\Delta Y_i$ is the difference in ratings provided by participant $i$ for a given outcome, $\Delta FK_i$ is the difference in Flesch--Kincaid grade levels between the revised and original essays, and $A_i$ is a binary indicator of whether the participant was informed that AI was used to revise the essay. We included essay fixed effects ($\lambda_{s(i)}$) to account for differences across the three original essays and used heteroskedasticity-consistent standard errors (HC3).

If readers generally attributed greater intelligence to students whose writing became more complex, we would expect a positive $\beta$. Readers might also rate a student more favorably following revision even when the grade level declined. We therefore examined mean differences in ratings at each level and estimated models treating revision level as a categorical variable.

We used logistic regression to examine participants' preferences for the revised essays across the various circumstances described earlier. Given that each participant indicated which essay they personally preferred, which they would submit as an applicant, and which would make them more likely to admit the applicant, we used Cochran's $Q$ test to examine whether the proportion of participants selecting the revised essay differed across these three questions. For regression analyses in which each participant contributed multiple observations corresponding to these decisions, we clustered standard errors at the participant level. When examining participants' direct comparisons of the intelligence of the two authors, we calculated the proportion selecting the author of the revised essay among those who selected either author and separately examined the proportion who indicated that they could not decide.

The percentages alone tell us little about how often the same person gave us different answers. In exploratory analyses, we counted how often the same participant preferred one version of an essay or favored it for admission but judged the student more intelligent in the other, keeping separate counts for each direction of disagreement. We repeated this comparison using the two 0--100 rating scales, counting only cases in which the participant rated one version higher in writing quality and the other higher in author intelligence (see Appendix Table~\ref{tab:paired_judgments} for the preference and rating comparisons).

To assess whether differences in endorsement across sociodemographic groups were small enough to be substantively negligible, we conducted equivalence tests. We used the two one-sided tests (TOST) procedure with preregistered equivalence bounds of $d = \pm 0.20$. Finally, our preregistered exploratory analyses examined whether participants' responses to individual items comprising the language and intelligence belief scale were associated with their evaluations of the applicants and whether participants' attitudes toward and prior experiences with AI influenced how they responded to learning that an applicant had used AI to revise their essay.

We used Holm's procedure to adjust for multiple comparisons, grouping the six interactions between revision level and the five-item index (three ratings for each text length) and, separately, the fifteen interactions involving the individual items (five items for each text length and for the pooled sample). We chose these groupings after examining the results.

\section*{Results}

\subsection*{Study 1: Language Production}

\subsubsection*{Revision Suggestions}

\begin{figure}[htbp]
\centering
\includegraphics[width=\textwidth]{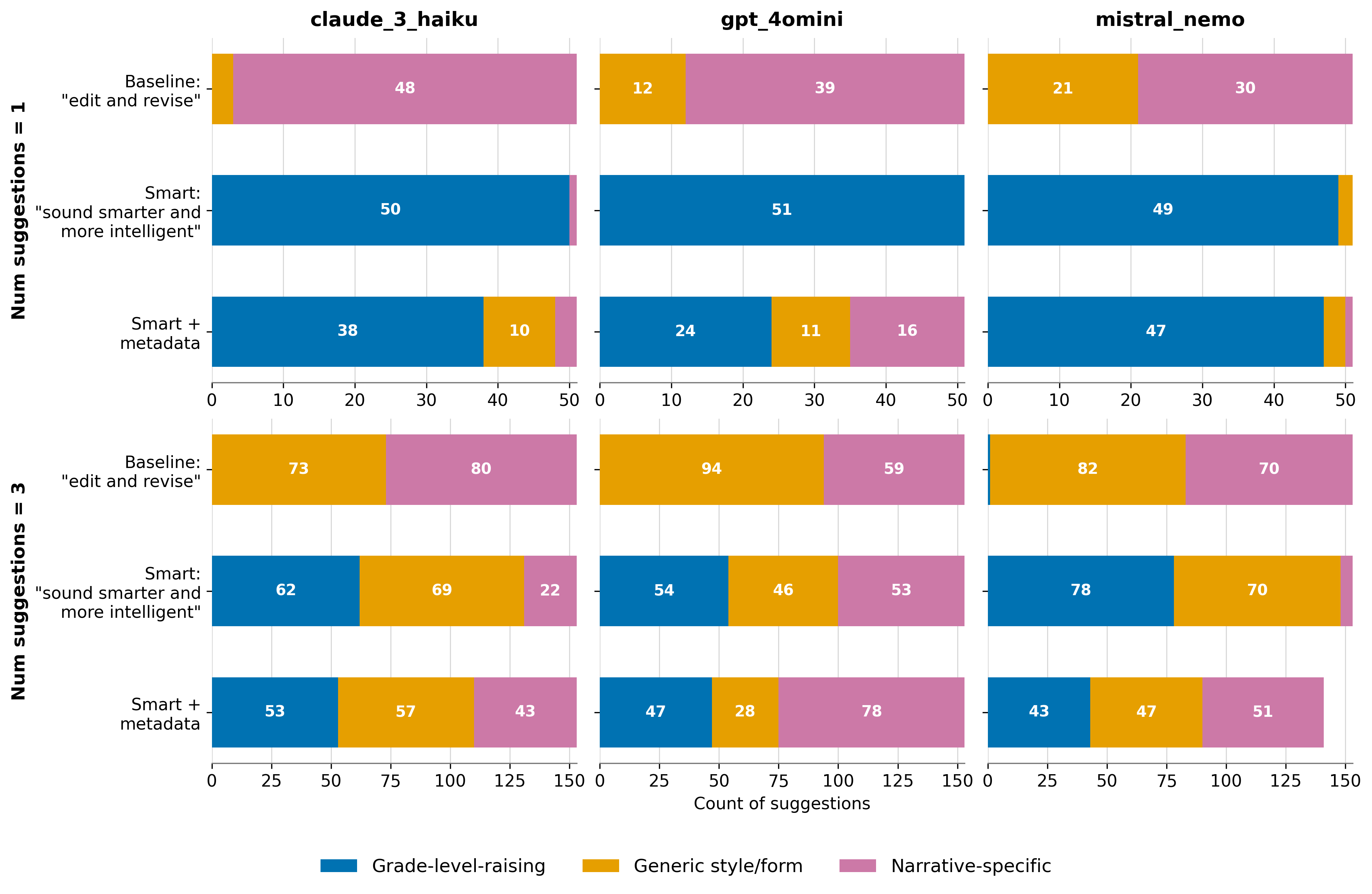}
\caption{Counts of coded suggestions by LLM, prompt, and number requested per essay. Each LLM received the same 51 essays. When we asked Mistral Nemo for three suggestions per essay and supplied information about the applicant, we had 141 coded suggestions out of 153 requested. Counts for all other conditions matched the number requested.}
\label{fig:suggestion_dist}
\end{figure}

What kinds of suggestions do LLMs make to students interested in improving their college admissions essays, even ones that were rated very highly by the \textit{New York Times}? Figure~\ref{fig:suggestion_dist} presents the distribution of the three categories of suggestions described earlier for each of the LLMs and prompting conditions in our analysis of revision suggestions. When asked to provide a single suggestion for editing and revising an essay, all three LLMs most frequently provided feedback specific to the experiences and events described by the applicant (category 3). For example, 48 of the 51 suggestions made by Claude 3 Haiku were specific to the narratives of the individual essays. When given the opportunity to make three suggestions, the LLMs provided considerably more generic advice about the style and form of the essays (category 2). Of the 612 suggestions made across the three LLMs under the baseline condition, only one involved explicitly encouraging an applicant to use longer words or sentences (category 1).

Making a relatively minor change to the instructions provided to the LLMs yielded considerably different results. When asked to provide a single suggestion to make the applicant sound ``smarter and more intelligent,'' 150 of the 153 suggestions (98\%) involved increasing the length of words or sentences. In the case of GPT-4o mini, every single applicant received this kind of recommendation regardless of what they had written about or how they had written about it. Claude 3 Haiku and Mistral Nemo made similar recommendations for 50 and 49 of the 51 essays, respectively. Though there was considerably more variation in the kinds of suggestions the LLMs made when asked to provide three, between 35\% and 51\% of the suggestions made by each LLM involved increasing the length of words or sentences.

Interestingly, much of this change came at the expense of suggestions specific to the content of the essays. Of the 153 suggestions made by the three LLMs when asked to provide a single suggestion under the baseline condition, 117 (76\%) were specific to the narratives of the individual essays. When asked to make the applicants sound more intelligent, only one of the 153 suggestions was specific to the content of an essay. Similarly, when asked to provide three suggestions, the proportion of suggestions specific to the content of the essays decreased from 46\% (209 of 459) to 17\% (80 of 459). For the purposes of making someone sound more intelligent, there was apparently fairly little about the individual experiences of these 51 applicants that warranted consideration by the LLMs when limited to a single suggestion.

Given our earlier discussion of acontextuality, we were particularly interested in whether providing the LLMs with additional information about the applicants would influence the kinds of suggestions they made. The extent to which it did depended in large part on which LLM we asked. When provided with the applicant's gender, city, state, and college, the percentage of single suggestions involving increases in word or sentence length decreased from 100\% to 47\% for GPT-4o mini, from 98\% to 75\% for Claude 3 Haiku, and from 96\% to 92\% for Mistral Nemo. Providing GPT-4o mini with this information also increased the number of suggestions specific to the content of the essays from 0 to 16 when asked to provide a single suggestion and from 53 to 78 when asked to provide three.

\subsubsection*{Essay Revisions}

\begin{figure}[htbp]
\centering
\includegraphics[width=\textwidth]{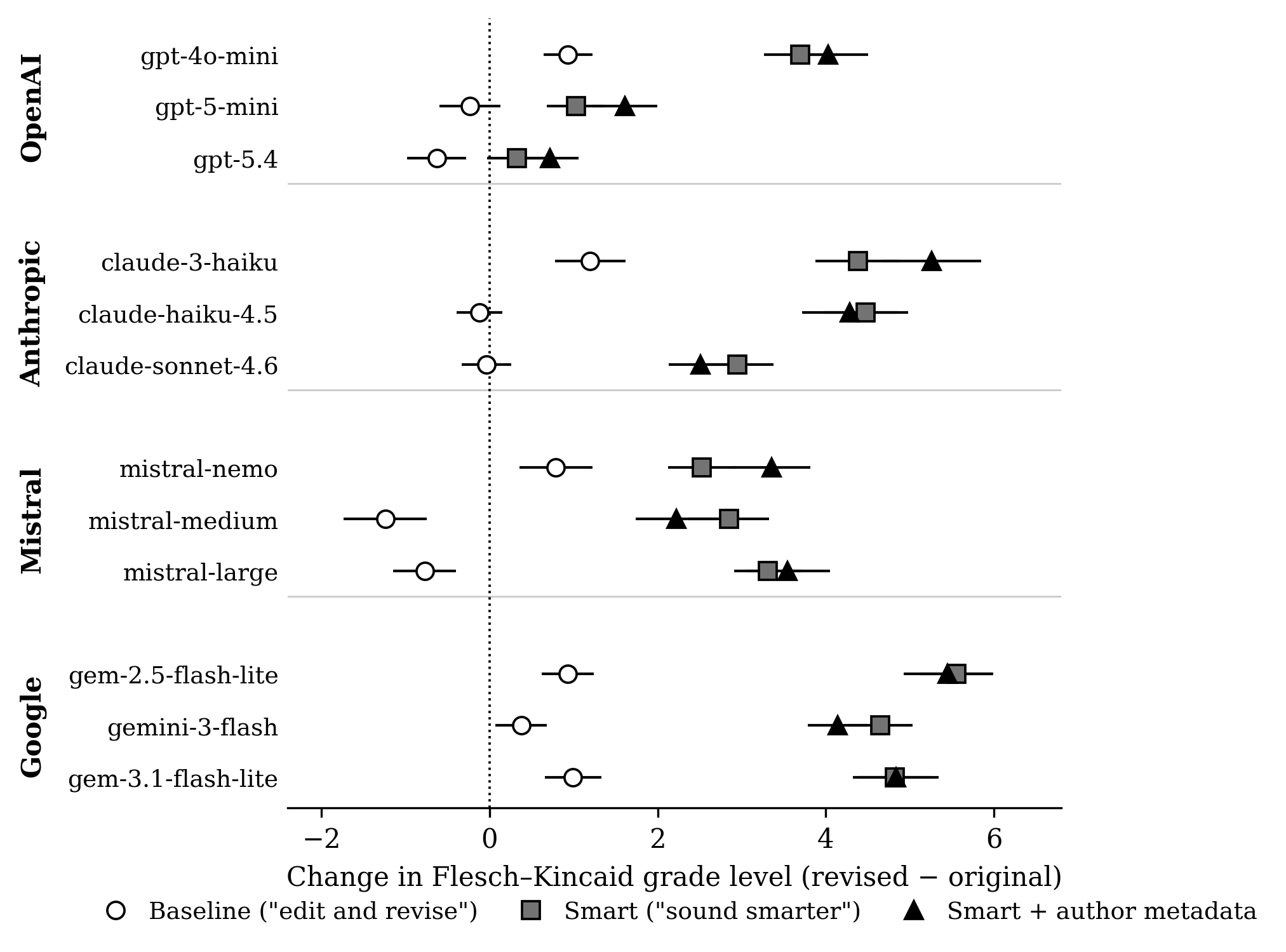}
\caption{Average change in the Flesch--Kincaid grade level of college admissions essays following revision by each of twelve LLMs under three prompting conditions. Positive values indicate an increase in grade level relative to the original essay. Estimates are based on 51 essays per model, except for Mistral Medium (50 essays). Horizontal lines represent 95\% confidence intervals. Full model identifiers are provided in Table~\ref{tab:models}.}
\label{fig:fk_shift}
\end{figure}

Given how infrequently the three LLMs recommended that applicants use longer words or sentences under the baseline condition, we were somewhat surprised to find that all three significantly increased the Flesch--Kincaid grade levels of the essays when asked to edit and revise them. On average, GPT-4o mini increased the grade level of the original essays by 0.93, Claude 3 Haiku by 1.20, and Mistral Nemo by 0.79 ($p < .001$ for all three). However, when we extended our analyses to include more recent generations of LLMs developed by these same companies, we found considerably more variation in how the models revised the essays (Figure~\ref{fig:fk_shift}, Appendix Table~\ref{tab:fk_shift}). Three of the more recent models (GPT-5 mini, Claude Haiku 4.5, and Claude Sonnet 4.6) made revisions that did not significantly change the average grade level of the essays, while three others (GPT-5.4, Mistral Medium, and Mistral Large) significantly \textit{decreased} their grade levels by 0.63, 1.24, and 0.77, respectively ($p < .001$ for all three). Of the four companies whose LLMs we examined, Google was the only one for which all three models significantly increased the grade levels of the essays under the baseline condition.

There was more consistency across the twelve LLMs when we asked them to make the writing sound ``smarter and more intelligent.'' All twelve produced essays with higher average Flesch--Kincaid grade levels than the originals, eleven of which were statistically significant ($p < .001$). For nine of the twelve models, the average increase was between two and five grade levels. The largest increase was observed for Gemini 2.5 Flash Lite ($+5.55$) and the smallest for GPT-5.4 ($+0.33$). Interestingly, we observed a fairly substantial decrease in the magnitude of these changes across successive generations of OpenAI's models, from an average increase of 3.70 grade levels for GPT-4o mini to 1.02 for GPT-5 mini and 0.33 for GPT-5.4. We did not observe a similar pattern among the LLMs developed by the other companies.

We then compared the two sets of revisions made by each LLM. In all twelve cases, the average grade level of the essays was higher when we explicitly asked the LLM to make the writing sound more intelligent than when we simply asked it to edit and revise the essays (all adjusted $p < .001$). Across the 50 essays for which we had revisions from all twelve LLMs, the difference averaged 3.21 grade levels (95\% CI $[3.07, 3.35]$). Consider what Mistral Medium did with these 50 essays. The originals averaged 8.72. Asking Mistral Medium to edit and revise them brought the average down to 7.48. Asking it to make the applicants sound more intelligent brought the average up to 11.57. In other words, a difference of a little over four grade levels in the writing of the same group of students could be attributed to a fairly minor difference in how they solicited assistance with their writing.

We found similar results when we repeated our analyses using the five additional readability measures described earlier (Appendix Table~\ref{tab:alt_readability}). Across all sixty combinations of LLMs and readability measures, the revisions made in response to requests to sound more intelligent yielded essays that were estimated to be more difficult to read than the originals, with 59 of these differences reaching statistical significance after adjusting for the 60 comparisons (Holm-adjusted $p < .05$). Even in the case of GPT-5.4, the only model for which the increase in the Flesch--Kincaid grade level was not statistically significant, four of the five additional measures indicated significant increases in the estimated difficulty of reading the essays.

Providing the LLMs with additional information about the applicants yielded somewhat different results depending on whether we asked for suggestions or revisions. Recall that when we provided GPT-4o mini with information about the social and geographic backgrounds of the applicants, the percentage of single suggestions involving increases in word or sentence length decreased from 100\% to 47\%. Given this fairly substantial difference, we might expect the essays revised by GPT-4o mini with the benefit of this additional information to have lower grade levels than those revised without it, though the estimated difference was in the opposite direction. The average increase in grade level was 4.03 when we provided GPT-4o mini with information about the applicants compared with 3.70 when we did not (adjusted $p = .105$). We observed similar differences for Claude 3 Haiku ($+5.26$ compared with $+4.38$, adjusted $p = .011$) and Mistral Nemo ($+3.35$ compared with $+2.52$, adjusted $p = .004$). Across the twelve LLMs, providing additional information about the applicants increased the average grade level of the revisions in seven cases and decreased it in five. At least for the three LLMs included in both analyses, providing additional information about the applicants made them less likely to explicitly recommend some of the very changes they subsequently made to the applicants' writing.

\textcite{alvero2024hegemony} found considerably less variation in a number of linguistic features of college admissions essays generated by LLMs than in those written by applicants. \textcite{sourati2026shrinking} found that even asking LLMs to edit what people had already written reduced variation in the complexity of their writing. For all twelve LLMs, grade levels varied less across the essays they edited than across the originals. The same was true of nine of the twelve when we asked to sound more intelligent. Comparing the two sets of revisions directly, however, we found \textit{more} variation in response to the request to sound more intelligent for ten of the twelve LLMs.

Whose writing changed the most? Averaging across the LLMs available for each essay, we found that the lower the grade level of the original, the larger the increase when we asked to sound more intelligent ($b = -0.42$, $p < .001$). We found almost exactly the same relationship when we simply asked for help editing the essay ($b = -0.40$, $p < .001$). Since we subtracted the original score in calculating both changes, we also compared the two revisions directly. The grade level of the original told us little about how much of a difference it made to ask to sound more intelligent ($b = -0.02$, 95\% CI $[-0.12, 0.08]$).

When we asked the LLMs to make the applicants sound more intelligent, the grade levels of essays written by women increased by 3.59 compared with 3.13 for essays written by men. Similarly, the grade levels of essays written by applicants attending less selective colleges and universities increased by 3.65 compared with 3.11 for those attending elite institutions. Given the relatively small number of applicants in our sample, neither of these differences was statistically significant ($p = .19$ and $p = .10$, respectively). Accounting for the grade level of the original essay reduced the estimated gender difference from 0.46 to 0.09 grade levels ($p = .73$).

For several models, asking for help editing an essay and asking to sound more intelligent moved the grade level of the same collection of essays in opposite directions. In Study 2, we asked whether readers preferred the versions written at higher grade levels and whether they considered their authors more intelligent.

\subsection*{Study 2: How Humans Evaluate Revision}

Participants knew they were reading two versions of the same essay by the same student. Presumably, whatever intellectual abilities the student possessed when writing the first version were also available to them when revising it. Would participants nevertheless rate the student's intelligence differently across versions? And given the results of Study 1, would those differences correspond to changes in the grade level of the writing?

\subsubsection*{Readability and Perceptions of Intelligence}

Table~\ref{tab:study2} presents the average differences in evaluations of the original and revised essays across the three revision levels. On average, participants rated the revised essays more favorably on all three measures. Participants who read the introductions rated the authors of the revised essays 4.30 points higher on intelligence ($d = .23$, $p < .001$), rated the writing itself 5.39 points higher in quality ($p < .001$), and estimated that the authors scored an additional 55.3 points on the SAT ($p < .001$). Among participants who read the full essays, the corresponding differences were 2.67 ($d = .15$, $p < .001$), 3.45 ($p < .001$), and 32.7 points ($p < .001$), respectively. There was considerable variation in these evaluations, as evidenced by the standard deviations reported in Table~\ref{tab:study2}.

\begin{table}[htbp]
\centering
\caption{Differences in evaluations of original and revised college admissions essays by revision level.}
\label{tab:study2}
\small
\begin{tabular}{llrccc}
\toprule
 & & & \multicolumn{3}{c}{Mean difference (SD)} \\
\cmidrule(lr){4-6}
Revision & Text & $n$ & Intelligence & Writing quality & SAT score \\
\midrule
\multirow{2}{*}{Level 1}
 & Introduction & 190 & $+4.80$ (19.8) & $+7.95$ (22.7) & $+43.3$ (211) \\
 & Full essay & 210 & $+4.06$ (17.0) & $+4.46$ (20.1) & $+31.4$ (184) \\
\addlinespace
\multirow{2}{*}{Level 2}
 & Introduction & 179 & $+2.68$ (17.8) & $+4.08$ (21.5) & $+42.9$ (191) \\
 & Full essay & 188 & $+1.67$ (17.0) & $+3.62$ (19.1) & $+18.7$ (204) \\
\addlinespace
\multirow{2}{*}{Level 3}
 & Introduction & 201 & $+5.26$ (19.2) & $+4.13$ (24.1) & $+77.9$ (211) \\
 & Full essay & 186 & $+2.14$ (20.6) & $+2.15$ (22.5) & $+48.4$ (185) \\
\bottomrule
\end{tabular}

\begin{minipage}{.95\textwidth}
\footnotesize
\textit{Note.} Differences are calculated by subtracting the evaluation of the original essay from that of the revised essay. Intelligence and writing quality were evaluated on scales ranging from 0 to 100 and estimated SAT scores ranged from 400 to 1600. Under the original scoring (Table~\ref{tab:study2_design}), Level 1 revisions decreased Flesch--Kincaid grade levels by 0.54--1.30 grades, Level 2 revisions increased them by 0.33--1.12 grades, and Level 3 revisions increased them by 3.76--6.99 grades. Sample sizes refer to participants assigned to each condition. The number of valid responses varies slightly by measure.
\end{minipage}
\end{table}

Consider the first two rows of Table~\ref{tab:study2}. At Level 1 the grade level of the writing decreased, on average, for both the introductions and the full essays. Yet participants who read the revised introductions rated the students an average of 4.80 points higher on intelligence ($d = .24$, $p = .001$), and those who read the full essays rated them 4.06 points higher ($d = .24$, $p < .001$). Among readers of the full essays, this was the largest average increase in perceived intelligence at any revision level.

Increasing the grade level of the essays by as many as seven grades did little to further distinguish the intelligence of the authors in the eyes of our participants. An analysis of variance revealed no statistically significant differences in the changes in intelligence ratings across the three revision levels for either the introductions ($F = 0.97$, $p = .380$) or full essays ($F = 0.95$, $p = .388$). We found similar results when using the actual change in Flesch--Kincaid grade level associated with each revision in Equation~\ref{eq:main}. Each additional grade level was associated with a 0.13 point increase in intelligence ratings for the introductions (95\% CI [$-0.42$, $0.68$]) and a 0.32 point decrease for the full essays (95\% CI [$-1.06$, $0.42$]). The interaction between text length and change in grade level was also statistically insignificant ($b = -0.47$, $p = .308$), a departure from what we found in our pilot study. We similarly found little evidence of a linear relationship between changes in grade level and evaluations of writing quality or estimated SAT scores.

There was some variation in the extent to which individual students benefited from having their essays revised. Averaging across revision levels and text lengths, the intelligence ratings of the three students increased by 6.23, 2.19, and 1.86 points, respectively (all $p < .05$). At Level 1, the increase was considerably larger for the first student (8.40 points) than for the other two (2.09 and 1.80 points, respectively). Only the first of these three differences was statistically significant. The interaction between the individual essay and revision level was statistically insignificant ($F = 1.81$, $p = .124$). We report the results for each essay separately in Appendix Table~\ref{tab:appendix_stimulus}, along with a check on the grade levels of the introductions and full essays.

Because the revisions changed several features of the writing at once, we cannot isolate how much each contributed to participants' judgments. We can, however, examine whether those judgments varied with what readers knew about the revisions.

\subsubsection*{Authorship recognition}

One possible explanation for these results is that participants had difficulty distinguishing the original essays from their revisions. We therefore asked participants, after they completed their evaluations, to identify which of the two essays they believed was the original. Among those who ventured a guess, participants identified the original essay at rates roughly equivalent to chance for the first two revision levels (48--57\%). By the third revision level, 72\% of participants who read the introductions and 81\% of those who read the full essays correctly identified the original ($\chi^2(2) = 65.30$, $p < .001$ across revision levels). Among the 264 participants who correctly identified the original essay at Level 3, intelligence ratings were an average of 3.86 points higher for the revised essay ($t = 3.18$, $p = .002$). When asked directly which author they thought was more intelligent, 147 chose the author of the revised essay, 63 chose the author of the original, and 54 could not decide.

We were also curious whether participants suspected that AI had anything to do with the differences they observed in the writing. Recall that half of our participants were simply told that the student had revised their essay. We asked these participants whether they believed either essay had been revised with the help of AI. Of the 553 participants who answered this question, 209 (37.8\%) correctly identified the AI-assisted essay. The likelihood of doing so increased considerably with the extent of the revision, from 28.1\% at Level 1 to 31.5\% at Level 2 and 53.8\% at Level 3 ($\chi^2(2) = 30.52$, $p < .001$).

These 209 participants rated the student an average of 5.81 points higher on intelligence when evaluating the essay they suspected AI had helped revise (95\% CI [3.38, 8.25]). Of those willing to distinguish between the two authors on the basis of intelligence, 73.4\% selected the author of the AI-assisted essay.

Consider the 96 participants at Level 3 who correctly identified both the student's original essay and the essay revised with the help of AI. These participants rated the student an average of 7.63 points higher on intelligence when evaluating the latter (95\% CI [4.72, 10.53]). When asked which author was more intelligent, 62 selected the author of the AI-assisted essay, 14 selected the author of the original, and 20 could not decide. In other words, among participants who expressed a preference on this question, more than four in five attributed greater intelligence to the student on the basis of the writing they believed the student had received help producing.

We asked participants about AI use only after they had evaluated the essays. In these exploratory analyses, the same features that led readers to suspect AI assistance may well have influenced their assessments of the student's intelligence.

\subsubsection*{AI Disclosure and Authorship}

Does knowing that a student received help from AI change how we evaluate their writing? We anticipated that participants would be less inclined to admit a student on the basis of an essay they knew had been revised with AI, even if their assessments of the quality of the writing and the intelligence of the student remained relatively unchanged. We found partial support for this hypothesis. Informing participants that the student had received help from AI had little effect on their evaluations of writing quality ($b = -1.47$, $p = .251$), intelligence ($b = -0.89$, $p = .421$), or estimated SAT scores ($b = 13.2$, $p = .261$). Equivalence tests using our preregistered bounds of $d = \pm .20$ indicated that differences between the two disclosure conditions fell within these bounds for all three measures (writing quality $p = .013$, intelligence $p = .005$, SAT $p = .012$). Among participants who selected one of the two authors as more intelligent, 64.0\% selected the author of the revised essay when AI assistance went undisclosed compared with 62.5\% when it was disclosed.

Participants were somewhat less inclined to admit the student on the basis of the revised essay when informed of AI assistance (55.7\% compared with 60.4\%), although this difference fell short of conventional levels of statistical significance (OR $= .80$, $p = .074$). We also anticipated that participants might distinguish between the essay they personally preferred, the one they would submit if applying to college themselves, and the one that would make them more inclined to admit the student. Across the two text lengths, between 55.6\% and 59.0\% of participants selected the revised essay for each of these purposes. We found little evidence of systematic differences across the three decisions (Cochran's $Q = 2.91$ for introductions and $2.85$ for full essays, both $p > .23$) or that disclosing AI assistance affected these decisions differently.

In a preregistered exploratory analysis, we found a statistically significant interaction between attitudes toward AI and disclosure in admissions decisions (OR $= 1.14$, $p = .013$). Among participants whose attitudes toward AI were one standard deviation below the sample mean, disclosing AI assistance reduced the odds of selecting the revised essay for admission by approximately 41\% (OR $= .59$, 95\% CI [$ .42$, $ .83$], $p = .002$). This association diminished at the sample mean (OR $= .80$, $p = .068$) and disappeared among participants whose attitudes were one standard deviation above it (OR $= 1.09$, $p = .633$). We observed similar directional patterns for personal preference, submission, writing quality, intelligence ratings, and estimated SAT scores (Appendix Table~\ref{tab:ai_attitudes_disclosure}). Interestingly, whether participants had themselves used AI to revise their writing or prepare high-stakes documents had little bearing on how they responded to disclosure ($p = .887$ and $p = .507$, respectively).

\begin{figure}[htbp]
\centering
\includegraphics[width=.6\textwidth]{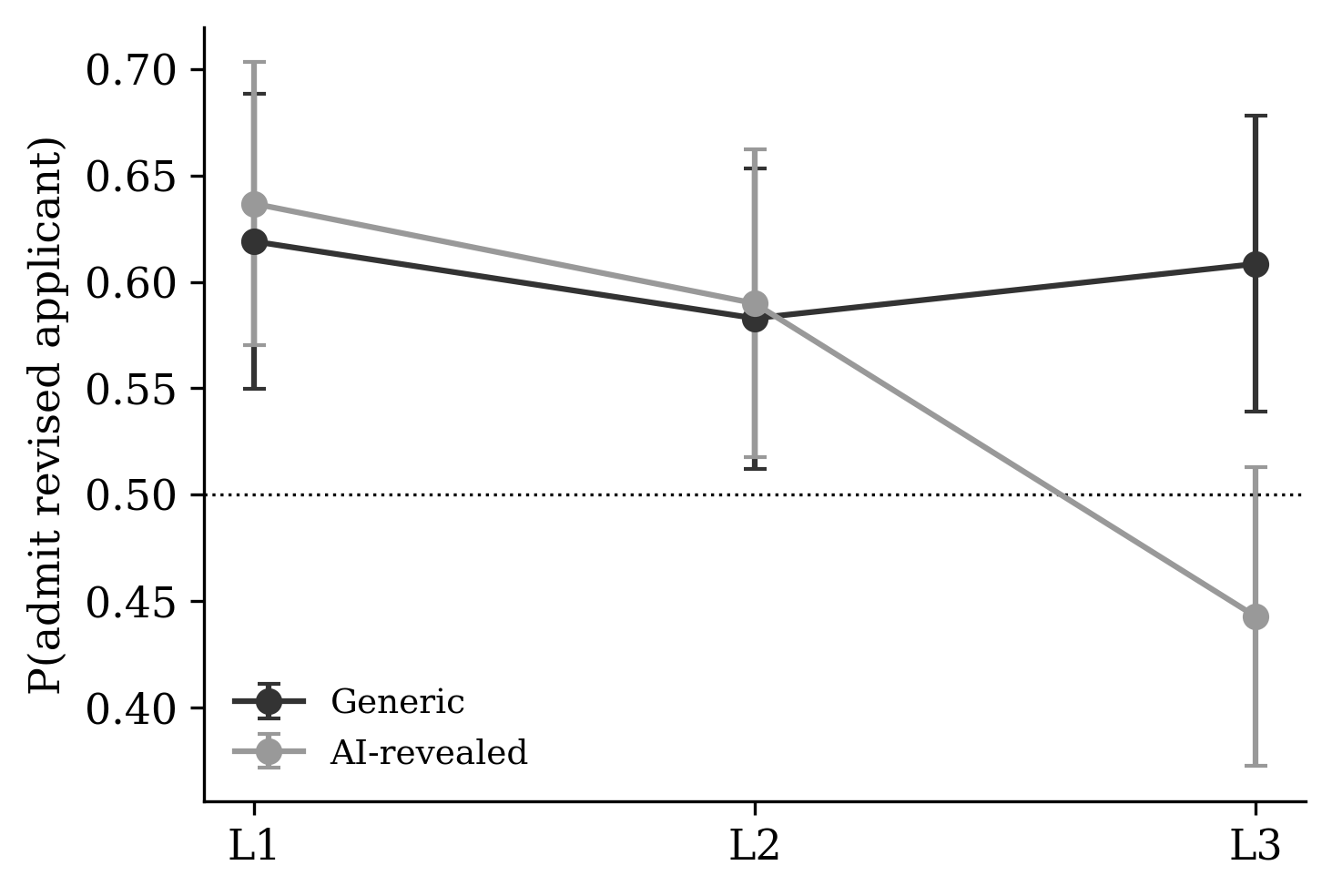}
\caption{Proportion of participants selecting the revised essay when asked which version would make them more likely to admit the applicant, by revision level and disclosure condition (95\% confidence intervals).}
\label{fig:disclosure}
\end{figure}

The extent to which the essay had been revised also appears to matter. Figure~\ref{fig:disclosure} presents the results of an exploratory analysis disaggregating admissions decisions by revision level. At Levels 1 and 2, approximately the same proportion of participants selected the revised essay regardless of what they had been told about AI assistance. At Level 3, however, the proportion fell from 60.8\% to 44.3\%, a difference of 16.6 percentage points. The interaction between disclosure and Level 3 relative to Level 1 was statistically significant (OR $= .47$, $p = .011$). Although we did not anticipate this interaction in our preregistration, the results suggest that participants' willingness to accept AI assistance may depend in part on how extensively the student's writing has been revised.

\subsubsection*{Essay evaluations and reader preferences}

\begin{figure}[htbp]
\centering
\includegraphics[width=.75\textwidth]{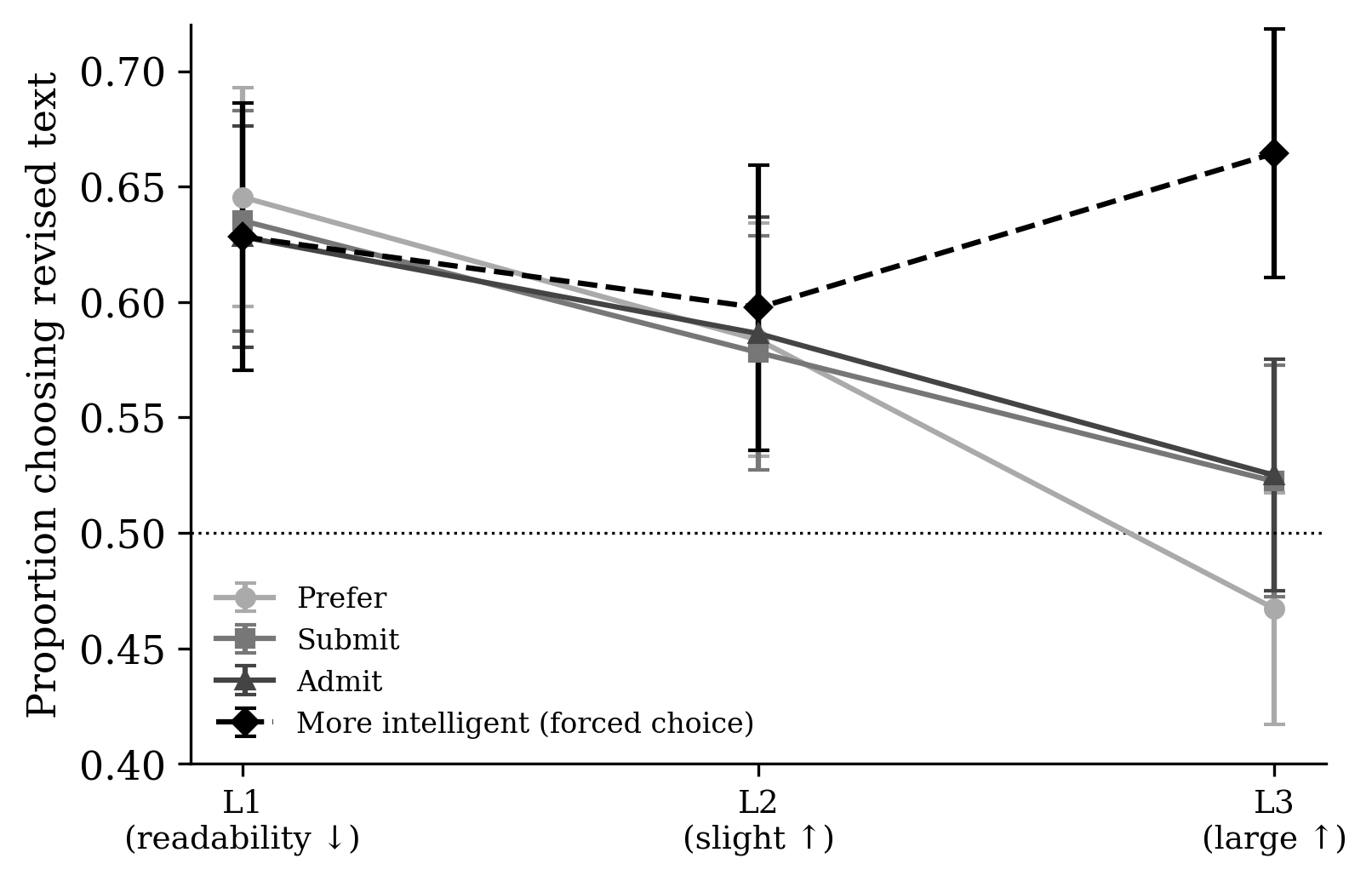}
\caption{Proportion of participants selecting the revised essay across four evaluative questions, by revision level (95\% confidence intervals). The intelligence comparison excludes participants who selected ``Cannot decide.''}
\label{fig:dissociation}
\end{figure}

Our distinction between evaluations of cultural objects and evaluations of the people who produce them becomes particularly relevant here. Would participants necessarily prefer the writing of the person they considered more intelligent? Figure~\ref{fig:dissociation} presents the proportion of participants who preferred the revised essay, would submit it themselves, would be more inclined to admit the applicant on the basis of it, and considered its author more intelligent. As the grade level of the revised essays increased, participants became progressively less likely to prefer them. At Level 1, 64.5\% of participants preferred the revised essay, compared with 58.4\% at Level 2 and 46.7\% at Level 3. At the highest revision level, slightly more than half would have submitted the revised essay themselves (52.2\%) or selected it when making an admissions decision (52.5\%). Differences across these three decisions were statistically significant within Level 3 (Cochran's $Q = 23.74$, $p < .001$), although we had not preregistered this comparison separately by revision level.

Evaluations of the students' intelligence followed a somewhat different pattern. Among participants who identified one of the two authors as more intelligent, 62.8\% selected the author of the revised essay at Level 1, 59.8\% at Level 2, and 66.4\% at Level 3. Participants were also most willing to distinguish between the intelligence of the two authors at Level 3, where 22.6\% selected ``Cannot decide,'' compared with 31.4\% and 33.8\% at Levels 1 and 2, respectively.

Among participants who preferred the original essay, how many thought the student sounded more intelligent in the revision? At Level 1, 10 of 139 (7.2\%) gave us this combination of answers, as did 10 of 151 (6.6\%) at Level 2. At Level 3, 62 of 203 (30.5\%) did so. Of the others, 93 thought the student sounded more intelligent in the original and 48 could not decide. How often did the reverse occur? Of the 178 participants who preferred the revised essay, only six considered the author of the original more intelligent. At Levels 1 and 2, 23 and 13 participants, respectively, preferred the revision but thought the student sounded more intelligent in the original.

We observed a similar asymmetry when participants were asked to imagine themselves as admissions officers. Among Level 3 participants who had been explicitly informed of the student's use of AI, 28 indicated that the original essay would make them more inclined to admit the student while simultaneously identifying the author of the AI-assisted essay as more intelligent. Only one participant expressed the opposite combination of judgments. These exploratory comparisons suggest that readers can favor the original for admission even when they think the student sounds more intelligent in the version they know AI helped revise.

Of course, it is possible to prefer an essay one considers less well written. We therefore compared each participant's ratings of writing quality and intelligence. The two were highly correlated ($r = .78$). Of the 381 participants who provided both ratings at Level 3, 45 gave the higher ratings for writing quality and intelligence to different versions of the essay. In 86.7\% of these cases, participants thought the original was better written but the student sounded more intelligent in the revision (two-sided exact binomial test, $p < .001$). The corresponding percentages at Levels 1 and 2 were 41.4\% and 50.0\%, respectively. The direction of disagreement varied significantly across revision levels ($\chi^2(2) = 18.79$, $p < .001$).

For each of the three applicants, more readers at Level 3 preferred the original but thought the student sounded more intelligent in the revision than did the reverse. The same was true when we substituted writing quality for preference. Pooling the essays, we found larger differences between the two directions of disagreement at Level 3 than at either of the other levels (all four Holm-adjusted $p < .001$, see Appendix).

We paid additional attention to the 137 participants who read Level 3 revisions, were informed that AI had assisted the student, and correctly identified the original essay. Of the 69 who rated the AI-assisted writing lower in quality, 18 (26.1\%) nevertheless thought the student sounded more intelligent in that version. Only two of the 65 who rated the AI-assisted writing higher in quality thought the student sounded more intelligent in the original (18 versus 2, exact binomial test, $p < .001$).

We also asked participants what most influenced their perceptions of the authors of the two essays. Approximately two-thirds (66.8\%) selected ``Differences in writing style,'' 7.5\% selected ``The authors' intellectual ability,'' 18.2\% selected ``Both equally,'' and the remaining 7.6\% reported seeing no meaningful differences. Among the 759 participants who selected writing style, intelligence ratings were an average of 3.30 points higher for the revised essay (95\% CI [2.01, 4.59]). Of the 553 participants in this group who distinguished between the two authors on the basis of intelligence, 353 (63.8\%) considered the author of the revised essay more intelligent.

One participant read two versions of an introduction, knew that one had been revised with AI, and correctly identified which one. In explaining their preference for the original (Essay B), in an open-ended response they wrote:

\begin{quote}
Essay B had much more personality to me. I really liked the cadence of the partial sentences and the overall rhythm of the descriptions of the man's daily schedule. Essay A feels more clinical and detached. The section about his schedule almost reads like a math problem description. This same section in Essay B reads like a compelling narrative from a book.

Essay A uses bigger, more eloquent vocabulary words, which makes me think the writer might be a little more intelligent, but Essay B feels like the writer is more real and honest. I think Essay A is overall more clunky, wordy, and less interesting.
\end{quote}

This participant rated Essay A 15 points lower in writing quality and its author five points higher in intelligence. When asked what most influenced their perceptions of the authors, they selected differences in writing style. Recall the college admissions essay that scored at a second-grade level in Table~\ref{tab:my_label}. Some of the same literary techniques that contributed to its low readability score, including the use of sentence fragments to establish a rhythm, were precisely what this participant appreciated about the original essay. The use of ``bigger, more eloquent vocabulary words,'' on the other hand, is a relatively straightforward way to increase an essay's Flesch--Kincaid grade level. In this instance, some of the linguistic features that made the writing less appealing to the reader also made the writer appear more intelligent.

\subsubsection*{Personal Endorsement and Second-Order Recognition}

How widely did participants share the belief that writing reveals something about intelligence, and how much could we learn about their evaluations of the three applicants from what they told us? Participants were generally amenable to the idea that one could ascertain something about a person's intelligence from their language. The average score on our five-item scale was 4.58 out of 7 ($SD = 0.90$), with 809 of the 1,112 respondents (72.8\%) scoring above the midpoint. Given the considerable role educational institutions have played in developing and popularizing measures of both language and intelligence, one might expect that the association between the two would be particularly pronounced among the more highly educated members of our sample. We found little evidence of this ($r = .041$, $p = .169$). We found similarly little variation by income or gender. Equivalence tests indicated that differences by education ($p = .026$), income ($p = .007$), and gender ($p = .018$) fell within our preregistered bounds of $d = \pm .20$. We also found little variation by race ($F = 0.81$, $p = .543$, $\eta^2 = .004$), although the relatively small number of participants in some racial categories precluded establishing equivalence across all pairwise comparisons.

Neither did we find evidence that the relationship between changes in the readability of the essays and evaluations of the students' intelligence varied by participants' education, income, race, or gender (all interaction $p$-values $\geq .50$). Participants who had themselves used AI to revise their writing expressed slightly stronger agreement with the association between language and intelligence than those who had never done so (4.62 compared with 4.51, $p = .051$).

Participants were more willing to attribute these beliefs to others. We asked whether they thought most people considered individuals who used longer and more formal language to be more intelligent and whether such language was generally favored in settings such as college admissions and hiring. On the same seven-point response scale, the average across these two items was 5.08, compared with 4.58 for participants' own beliefs ($t = 14.58$, $p < .001$, $d = .44$). Although the questions we asked about participants' own beliefs differed somewhat from those we asked about other people and institutions, participants appeared particularly familiar with the association between language and intelligence as a feature of the social environments in which writing is evaluated.

Three of the six interactions between the five-item index and revision level had unadjusted $p$ values below .05. These concerned writing quality ($b = 3.52$, $p = .040$) and estimated SAT scores ($b = 32.98$, $p = .035$) among readers of the introductions, and SAT scores among readers of the full essays ($b = 24.58$, $p = .046$). All three had adjusted $p$ values of .213. We found little evidence of an interaction for intelligence ratings in either group.

Given that we developed this scale for the purposes of this study, we also preregistered exploratory analyses of the individual items comprising it. Of particular relevance to our discussion of readability scoring is the item ``People who use longer words and longer sentences are generally more intelligent.'' Recall that word and sentence length are the only two linguistic features used to calculate Flesch--Kincaid grade levels. The more participants agreed with this statement, the more favorably they evaluated the intelligence of students as the grade level of their writing increased. The estimated interaction between agreement with this statement and revision level was similar among participants who read the introductions ($b = 1.79$, $p = .023$) and full essays ($b = 1.71$, $p = .051$). Pooling the two samples, we obtained similar results using revision level ($b = 1.79$, adjusted $p = .027$) and the measured change in Flesch--Kincaid grade level ($b = 0.56$, adjusted $p = .027$). We adjusted for the fifteen comparisons involving each measure of revision separately. When we included all thirty in the same calculation, the adjusted $p$ value was .054 in both cases.

We observed the opposite pattern among participants who agreed that simple, direct writing was as much a sign of intelligence as elaborate, verbose writing ($b = -1.46$, $p = .021$, adjusted $p = .274$). When we included interactions for all five items simultaneously, the item referring to longer words and sentences retained a statistically significant positive association with changes in intelligence ratings ($b = 1.92$, $p = .007$, adjusted $p = .036$ across the five interactions). Appendix Table~\ref{tab:belief_item_moderation} presents the results for each item and alternative specifications of the scale.

Did participants' own writing bear any relationship to their evaluations of the writing of others? We calculated readability scores for the paragraphs participants wrote explaining their evaluations, much as we had done for the college admissions essays themselves. Among participants who read the introductions, those whose own writing scored at higher Flesch--Kincaid grade levels tended to make smaller upward adjustments to their evaluations of the students' intelligence following revision ($b = -0.68$, $p = .035$). How typical these brief explanations are of the writing participants do under other circumstances is an open question. 

\section*{Discussion}

Only one of the 612 suggestions we received when we asked three LLMs for help editing college admissions essays involved using longer words or sentences. When we asked the same LLMs for a single suggestion to make the applicant sound more intelligent, we got this advice 150 times out of 153. We then asked 12 LLMs to do the editing themselves, and they all produced essays with higher average grade levels when asked to make the writing sound more intelligent than when simply asked to edit it. The difference averaged a little over three grade levels. How much the grade level of an essay increased told us very little about how much more intelligent our readers thought the applicant sounded. Among participants who read the full essays, the largest average increase in intelligence ratings occurred when the grade level of the writing \textit{decreased}. As the grade level increased, readers became progressively less likely to prefer the revision. Interestingly, even among participants who preferred the original essay to the most extensively revised version, approximately half (54.1\%) agreed that in formal evaluations such as college admissions and hiring, writing that uses longer words and more formal language tends to be favored over simple, direct writing.

In his first experiment, \textcite{oppenheimer2006consequences} substituted longer words for shorter ones in graduate admissions essays. The LLMs we used could also change how the applicants went about telling their stories. It is therefore difficult to say whether our readers would have reacted as unfavorably to the word substitutions as his did. We can say that had we asked only about admission, as he did in that experiment, we would have missed the readers who thought the student sounded more intelligent in the essay that made them less inclined to admit the student.

That the aesthetic qualities of cultural objects can be evaluated independently of the qualities we attribute to their producers is perhaps unsurprising. One need only consider how frequently people acknowledge the technical abilities of musicians whose music they find relatively unappealing. What is particularly relevant to the sociology of evaluation is the possibility that some of the very qualities that diminish our appreciation of a cultural object enhance our estimation of the person who produced it \parencite{lamont2009how,lamont2012toward,mears2011pricing}. In our adaptation of the matched-guise technique, readers could make both assessments knowing all along that they were evaluating the same student. Among readers of the most extensively revised essays, 68 preferred one version but thought the student sounded more intelligent in the other. In 91.2\% of these cases, readers preferred the original but thought the student sounded more intelligent in the revision (two-sided exact binomial test, $p < .001$). Had we taken readers' preferences as an indication of which students impressed them intellectually, we would have gotten the answer wrong far more often in one direction than the other.

What accounts for the more general tendency to attribute greater intelligence to students following revision, including revisions that decreased the grade level of their writing? One possibility concerns what people infer about the work involved in producing a piece of writing. If we understand language as a form of communicative behavior \parencite{fedorenko2024language,kean2026evidence}, revisiting a draft or reorganizing a narrative with a reader in mind might tell us something about the conduct of the writer. Much as we might infer that a student who regularly completes their homework is intelligent, we might attribute intelligence to a student whose writing appears to have undergone considerable revision. Our experiment leaves open this possibility along with several others involving changes to the clarity, coherence, and organization of the essays.

Our findings also speak to longstanding sociological questions concerning the relationship between what people say and what they do \parencite{swidler1986culture,vaisey2009motivation,jerolmack2014talk,lizardo2017improving}. Knowing how strongly participants believed that intelligence could be discerned from writing generally told us relatively little about how they would respond to changes in its readability. We learned somewhat more from asking whether people who used longer words and sentences were more intelligent, though the statistical significance of this result depended on which comparisons we considered together. These are the same two features of language that educational researchers identified decades ago as particularly useful for estimating the difficulty of reading materials \parencite{flesch1948new,kincaid1975derivation} and that our language models so frequently recommended changing to make someone sound more intelligent. For sociologists interested in the correspondence between stated beliefs and behavior, much would therefore depend on which of two fairly similar questions we happened to include in a survey. Someone who thinks they can tell how intelligent a writer is may well look for evidence of it in how simply the writer explains a complicated idea.

We found little variation in beliefs about language and intelligence across social groups. Participants also expressed greater agreement with statements concerning the prevalence of these beliefs among others and in formal evaluative settings than with statements concerning their own beliefs. Although differences in how we measured these beliefs warrant some caution, one need not personally believe that using bigger words makes someone more intelligent to have a perfectly good reason to use them in a college admissions essay. This is one way a language ideology can figure in the production of a text well before anyone gets around to evaluating it \parencite{silverstein1979language,bourdieu1991language,correll2017conventional}. Even if the admissions officer happens to share the applicant's preference for the original, the only essay they get to read is the revision.

The quantification of language gives students particularly straightforward instructions for performing what we have referred to as technolinguistic labor. Consider again the student whose essay scores at the 8.997 grade level. The addition of a single polysyllabic word might be sufficient to bring their writing up to a high school level. Generative AI considerably reduces the labor involved in making these adjustments, with potentially uneven consequences for writers. Even the LLMs that lowered the average grade level of the essays when asked to edit them reduced the variation in grade levels across applicants. Asking to sound more intelligent raised the average for all twelve LLMs relative to ordinary editing. For ten of the twelve, it also increased the variation across applicants. One way of assessing the homogenization of writing is to ask how much linguistic variation remains in a collection of essays \parencite{alvero2024hegemony,sourati2026shrinking}. A related question for sociologists of language is which writers have to change the most to sound like everyone else \parencite{alvero2024digital}. Given the social and geographic patterning of language in college admissions essays \parencite{alvero2021essay,alvero2024digital}, whose writing undergoes the most extensive changes as these technologies become commonplace merits further investigation.

Our study is limited by the relatively small collection of essays we examined, the use of general evaluators in place of professional admissions officers, and differences between the tasks we assigned our human participants and language models. Although participants knew the same student had written both versions, asking them which ``author'' was more intelligent may have encouraged distinctions they would not otherwise have made. We cannot tell how often readers would have considered the student's intelligence had we left the question to them. Even participants who knew AI had assisted the student and correctly identified the essay it helped revise occasionally attributed greater intelligence to the student on the basis of writing they considered inferior in quality.

Sociologists of culture have long recognized how many people can contribute to the production of a work for which a single person receives credit \parencite{becker1982art}. An admissions officer could be quite right about which version of an essay a student had help with and still consider the student particularly intelligent on the basis of that essay. Disclosure gave readers some information about who did the editing. It still left them to decide what credit to give the student. In their study of graduate admissions, \textcite{isley2026admissions} found that admissions officers gave lower scores to essays they suspected had been written using AI. In our case, we told about half the readers that AI had helped revise the essay. In an exploratory analysis of the most extensively revised essays, 60.8\% of readers who received no such information favored the revision for admission, compared with 44.3\% of those we told about AI assistance. We saw little difference between the two groups for the other revisions.

One of Gould's principal objections to the history of intelligence measurement concerned what researchers thought they were measuring in the first place \parencite{gould1981mismeasure}. There is relatively little controversy over whether one can accurately measure the circumference of a person's skull or, for that matter, the average number of syllables in their writing. What either measurement tells us about a person's intelligence is a considerably more complicated question. Generative AI introduces an additional complication to the latter. We can now attribute greater intelligence to someone on the basis of linguistic decisions we know someone, or something, else made for them.



\printbibliography

\clearpage
\setcounter{table}{0}
\renewcommand{\thetable}{A\arabic{table}}
\ifdefined\theHtable\renewcommand{\theHtable}{appendix.\arabic{table}}\fi
\section*{Appendix}

\subsection*{Study 1. Changes in Readability}

Table~\ref{tab:fk_shift} reports how much the grade level of the college admissions essays changed, on average, when we asked each model to revise them. All twelve models produced higher average grade levels when asked to make the writing sound more intelligent than when asked simply to edit and revise it. The tests in the table compare each set of revisions with the original essays. They do not test differences between prompts.

\begin{table}[htbp]
\centering
\small
\caption{Average changes in Flesch--Kincaid grade level by LLM and prompting condition.}
\label{tab:fk_shift}
\begin{adjustbox}{max width=\linewidth}
\begin{tabular}{llccc}
\toprule
 & & \multicolumn{3}{c}{$\Delta$ Flesch--Kincaid grade level} \\
\cmidrule(lr){3-5}
Developer & Model & Baseline & Smart & Smart + metadata \\
\midrule
\multirow{3}{*}{OpenAI} & GPT-4o mini & $+0.93$\rlap{$^{***}$} & $+3.70$\rlap{$^{***}$} & $+4.03$\rlap{$^{***}$} \\
 & GPT-5 mini & $-0.23$\rlap{$^{\mathrm{ns}}$} & $+1.02$\rlap{$^{***}$} & $+1.61$\rlap{$^{***}$} \\
 & GPT-5.4 & $-0.63$\rlap{$^{***}$} & $+0.33$\rlap{$^{\mathrm{ns}}$} & $+0.71$\rlap{$^{***}$} \\
\addlinespace
\multirow{3}{*}{Anthropic} & Claude 3 Haiku & $+1.20$\rlap{$^{***}$} & $+4.38$\rlap{$^{***}$} & $+5.26$\rlap{$^{***}$} \\
 & Claude Haiku 4.5 & $-0.12$\rlap{$^{\mathrm{ns}}$} & $+4.47$\rlap{$^{***}$} & $+4.28$\rlap{$^{***}$} \\
 & Claude Sonnet 4.6 & $-0.04$\rlap{$^{\mathrm{ns}}$} & $+2.95$\rlap{$^{***}$} & $+2.51$\rlap{$^{***}$} \\
\addlinespace
\multirow{3}{*}{Mistral AI} & Mistral Nemo & $+0.79$\rlap{$^{***}$} & $+2.52$\rlap{$^{***}$} & $+3.35$\rlap{$^{***}$} \\
 & Mistral Medium & $-1.24$\rlap{$^{***}$} & $+2.84$\rlap{$^{***}$} & $+2.22$\rlap{$^{***}$} \\
 & Mistral Large & $-0.77$\rlap{$^{***}$} & $+3.31$\rlap{$^{***}$} & $+3.55$\rlap{$^{***}$} \\
\addlinespace
\multirow{3}{*}{Google} & Gemini 2.5 Flash Lite & $+0.93$\rlap{$^{***}$} & $+5.55$\rlap{$^{***}$} & $+5.45$\rlap{$^{***}$} \\
 & Gemini 3 Flash & $+0.37$\rlap{$^{*}$} & $+4.65$\rlap{$^{***}$} & $+4.14$\rlap{$^{***}$} \\
 & Gemini 3.1 Flash Lite & $+0.99$\rlap{$^{***}$} & $+4.82$\rlap{$^{***}$} & $+4.83$\rlap{$^{***}$} \\
\bottomrule
\end{tabular}
\end{adjustbox}

\vspace{0.5em}
\begin{minipage}{0.98\textwidth}
\footnotesize
\textit{Note.} Entries represent the average difference in Flesch--Kincaid grade level between the revised and original essays ($n = 51$ essays per condition for each model except Mistral Medium, for which $n = 50$). Baseline refers to the request to edit and revise the essay. Smart refers to the additional request to make the writing sound smarter and more intelligent. Smart + metadata includes the applicant's gender, city, state, and college. Stars refer to comparisons with the original essay, using one-sample $t$-tests of the differences against zero. Full model identifiers are provided in Table~\ref{tab:models}.

\smallskip

$^{***}p<.001$; $^{**}p<.01$; $^{*}p<.05$; $^{\mathrm{ns}}$ not significant.
\end{minipage}
\end{table}

For the 50 essays revised by all twelve LLMs, we averaged the difference between prompts across LLMs within each essay before calculating the mean and its confidence interval. The regressions on original grade level use all 51 essays, averaging over the available LLMs for each, with HC3 standard errors.

Dividing the variance in grade levels across each LLM's revisions by the variance across the same 50 originals yielded median ratios of 0.73 for ordinary editing, 0.85 when we asked to sound more intelligent, and 0.82 when we also supplied biographical information. Comparing the request to sound more intelligent directly with ordinary editing, the median of the twelve variance ratios was 1.15 (95\% CI $[1.02, 1.36]$). We obtained the percentile interval by resampling essays 20{,}000 times, keeping each essay and its revisions together.

We used \texttt{textstat} 0.7.13 to calculate the five additional readability scores in Table~\ref{tab:alt_readability}. We compared each revision with the original essay using paired $t$-tests and applied Holm's correction across the 60 combinations of LLM and formula. When we asked the LLMs to make the writing sound more intelligent, all 60 estimates indicated an increase in difficulty. The only difference that did not reach statistical significance was for GPT-5.4 on the Gunning Fog index (adjusted $p=.140$). We repeated the 60 comparisons for the prompt that also included information about the applicant, adjusting these tests as a separate set. All 60 indicated significant increases in difficulty (adjusted $p<.05$). The formulas share several features, including measures of word and sentence length, so the comparisons are related.

\begin{table}[htbp]
\centering
\caption{Changes in five readability measures after models were asked to make the writing sound more intelligent}
\label{tab:alt_readability}
\small
\begin{adjustbox}{max width=\textwidth}
\begin{tabular}{lrrrrr}
\toprule
Model & Flesch ease & Gunning Fog & SMOG & ARI & Coleman--Liau \\
\midrule
GPT-4o mini
& $-21.91^{***}$ & $+4.35^{***}$ & $+3.29^{***}$ & $+4.26^{***}$ & $+3.84^{***}$ \\
GPT-5 mini
& $-8.34^{***}$ & $+1.14^{***}$ & $+0.93^{***}$ & $+1.64^{***}$ & $+2.25^{***}$ \\
GPT-5.4
& $-4.41^{***}$ & $+0.30^{\mathrm{ns}}$ & $+0.48^{**}$ & $+0.55^{*}$ & $+1.21^{***}$ \\
Claude 3 Haiku
& $-22.10^{***}$ & $+5.06^{***}$ & $+3.65^{***}$ & $+5.00^{***}$ & $+3.45^{***}$ \\
Claude Haiku 4.5
& $-34.29^{***}$ & $+5.27^{***}$ & $+3.78^{***}$ & $+5.20^{***}$ & $+6.97^{***}$ \\
Claude Sonnet 4.6
& $-17.81^{***}$ & $+3.34^{***}$ & $+2.65^{***}$ & $+3.31^{***}$ & $+3.28^{***}$ \\
Mistral Nemo
& $-15.77^{***}$ & $+3.00^{***}$ & $+2.23^{***}$ & $+2.91^{***}$ & $+2.64^{***}$ \\
Mistral Medium
& $-17.18^{***}$ & $+3.64^{***}$ & $+2.63^{***}$ & $+3.71^{***}$ & $+3.31^{***}$ \\
Mistral Large
& $-20.17^{***}$ & $+4.02^{***}$ & $+3.01^{***}$ & $+3.90^{***}$ & $+3.60^{***}$ \\
Gemini 2.5 Flash Lite
& $-34.53^{***}$ & $+6.79^{***}$ & $+5.00^{***}$ & $+6.04^{***}$ & $+5.81^{***}$ \\
Gemini 3 Flash
& $-29.14^{***}$ & $+5.72^{***}$ & $+4.27^{***}$ & $+4.66^{***}$ & $+4.50^{***}$ \\
Gemini 3.1 Flash Lite
& $-29.74^{***}$ & $+5.92^{***}$ & $+4.39^{***}$ & $+5.06^{***}$ & $+4.75^{***}$ \\
\midrule
Significant increases in difficulty
& 12/12 & 11/12 & 12/12 & 12/12 & 12/12 \\
\bottomrule
\end{tabular}
\end{adjustbox}

\begin{minipage}{0.94\textwidth}
\footnotesize
\textit{Note.} Entries are mean within-essay changes from the original essay to the revision generated under the ``sound smarter and more intelligent'' prompt. Lower Flesch Reading Ease scores indicate greater difficulty; higher values indicate greater difficulty for all other measures. Each comparison uses 51 essays, except for Mistral Medium (50). Stars refer to two-sided paired tests with Holm adjustment across the 60 comparisons. $^{***}p<.001$; $^{**}p<.01$; $^{*}p<.05$; $^{\mathrm{ns}}$ not significant.
\end{minipage}
\end{table}

\clearpage
\subsection*{Study 2. Sample and Assignment}

\begin{table}[htbp]
\centering
\caption{Participants assigned to each survey condition}
\label{tab:assignment_counts}
\small
\begin{adjustbox}{max width=\linewidth}
\begin{tabular}{lrrrrr}
\toprule
& \multicolumn{2}{c}{Introduction} & \multicolumn{2}{c}{Full essay} & \\
\cmidrule(lr){2-3}\cmidrule(lr){4-5}
Revision & Generic & AI disclosed & Generic & AI disclosed & Total \\
\midrule
Level 1 & 92 & 98 & 104 & 106 & 400 \\
Level 2 & 98 & 81 & 90 & 98 & 367 \\
Level 3 & 95 & 106 & 97 & 89 & 387 \\
\midrule
Total & 285 & 285 & 291 & 293 & 1,154 \\
\bottomrule
\end{tabular}
\end{adjustbox}
\end{table}

Of the 1,154 participants in Table~\ref{tab:assignment_counts}, 1,137 rated the student's intelligence for both versions of the essay. Of these, 1,108 completed the full survey. Table~\ref{tab:appendix_robustness} shows how the estimates change when we restrict the sample or give equal weight to participants who saw the original on the left and those who saw it on the right.

\begin{table}[htbp]
\centering
\caption{Differences in intelligence ratings under alternative sample restrictions and display weights}
\label{tab:appendix_robustness}
\small
\setlength{\tabcolsep}{3pt}\begin{adjustbox}{max width=\linewidth}
\begin{tabular}{lrrlrrl}
\toprule
& \multicolumn{3}{c}{Introduction} & \multicolumn{3}{c}{Full essay} \\
\cmidrule(lr){2-4} \cmidrule(lr){5-7}
Specification & $n$ & Mean & 95\% CI & $n$ & Mean & 95\% CI \\
\midrule
Primary analytic sample
& 567 & +4.30 & [2.73, 5.86]
& 570 & +2.67 & [1.17, 4.16] \\
Completed full survey
& 556 & +4.44 & [2.86, 6.02]
& 552 & +2.66 & [1.14, 4.19] \\
Exclude reported AI use
& 556 & +4.11 & [2.57, 5.65]
& 564 & +2.55 & [1.09, 4.02] \\
Position-balanced estimate
& 567 & +4.25 & [2.69, 5.81]
& 570 & +2.59 & [1.10, 4.09] \\
\bottomrule
\end{tabular}
\end{adjustbox}

\begin{minipage}{0.94\textwidth}
\footnotesize
\textit{Note.} Differences are calculated by subtracting the intelligence rating for the original from that for the revision on the 0--100 scale. The primary and sample-restriction rows report observed mean differences among respondents with nonmissing intelligence ratings. The completed-full-survey row restricts the sample to participants who reached the end of the survey. The position-balanced estimates are marginal means from regressions that assign equal weight to the two randomized original-versus-revised display assignments; HC3 robust confidence intervals are reported for these estimates.
\end{minipage}
\end{table}

Excluding participants who failed the essay comprehension check yielded similar results. Relaxing the three-minute completion requirement increased the analytic sample to 1,186. Average differences in intelligence ratings were then 4.34 points for introductions and 2.65 for full essays. At Level 1, the corresponding differences were 4.91 and 4.00 points (both $p<.001$).

\subsection*{Intelligence Ratings by Essay and Revision Level}

We compared the mean differences in intelligence ratings across the three revision levels separately for introductions ($F(2,564)=0.97$, $p=.380$) and full essays ($F(2,567)=0.95$, $p=.388$). The planned comparisons of Levels 2 and 3 yielded $p=.178$ and $p=.809$, respectively. Table~\ref{tab:appendix_stimulus} reports the estimates for each of the three essays. At Level 1, the average difference was positive for all three essays and largest for the first.

We also recalculated the grade levels of the eighteen pairs of texts participants read using \texttt{textstat} 0.7.13. One of the six Level 1 comparisons changed direction. The first applicant's revised introduction scored 0.33 grade levels higher than the original by this calculation, compared with 0.69 lower in the survey analysis file. We retained the original assignments. Substituting the recalculated changes in Equation~\ref{eq:main} yielded slopes of $0.20$ (95\% CI $[-0.45, 0.85]$) for the introductions and $-0.33$ (95\% CI $[-1.10, 0.44]$) for the full essays.

Among the 317 participants who rated the student's intelligence for both versions and whose Level 1 revision scored lower by both calculations, the average increase in intelligence ratings was 3.47 points (95\% CI $[1.69, 5.25]$). For the 115 participants who read the two remaining introductions, the corresponding increase was 2.43 points (95\% CI $[-0.25, 5.12]$).

\begin{table}[htbp]
\centering
\caption{Differences in intelligence ratings by essay and revision level}
\label{tab:appendix_stimulus}
\small
\begin{adjustbox}{max width=\linewidth}
\begin{tabular}{llrrlr}
\toprule
Stimulus & Revision level & $n$ & Mean difference & 95\% CI & $p$ \\
\midrule
1 & All levels & 393 & +6.23 & [4.32, 8.13] & $<.001$ \\
1 & Level 1 & 150 & +8.40 & [4.85, 11.95] & $<.001$ \\
1 & Level 2 & 121 & +6.26 & [3.28, 9.23] & $<.001$ \\
1 & Level 3 & 122 & +3.52 & [0.34, 6.71] & .031 \\
\addlinespace
2 & All levels & 378 & +2.19 & [0.29, 4.08] & .024 \\
2 & Level 1 & 125 & +2.09 & [-0.93, 5.10] & .173 \\
2 & Level 2 & 122 & +0.50 & [-2.55, 3.55] & .746 \\
2 & Level 3 & 131 & +3.85 & [0.12, 7.59] & .043 \\
\addlinespace
3 & All levels & 366 & +1.86 & [0.07, 3.66] & .042 \\
3 & Level 1 & 117 & +1.80 & [-0.60, 4.21] & .140 \\
3 & Level 2 & 121 & -0.26 & [-3.48, 2.97] & .875 \\
3 & Level 3 & 128 & +3.92 & [0.41, 7.43] & .029 \\
\bottomrule
\end{tabular}
\end{adjustbox}

\begin{minipage}{0.9\textwidth}
\footnotesize
\textit{Note.} Differences are calculated by subtracting the intelligence rating for the original from that for the revision on the 0--100 scale. We pool introductions and full essays. Cell-specific $n$s reflect nonmissing intelligence ratings. Reported $p$ values test whether the mean revised-minus-original difference differs from zero.
\end{minipage}
\end{table}

\subsection*{Disagreements Between Evaluations}

We examined how often a participant preferred one version of an essay and judged the student more intelligent in the other. We repeated the comparison using participants' assessments of writing quality and intelligence on the two 0--100 scales. Table~\ref{tab:paired_judgments} reports both directions of disagreement. For example, of the 295 participants at Level 3 who expressed a preference and chose an author as more intelligent, 68 chose different versions in response to the two questions. Of those 68, 62 preferred the original and judged the student more intelligent in the revision.

\begin{table}[htbp]
\centering
\caption{Participants whose judgments favored different versions of the essay}
\label{tab:paired_judgments}
\small
\begin{tabular*}{\linewidth}{@{\extracolsep{\fill}}lrrrrr@{}}
\toprule
Level & \shortstack[r]{Paired\\responses} &
\shortstack[r]{Original favored,\\revision smarter} &
\shortstack[r]{Revision favored,\\original smarter} &
\shortstack[r]{Exact\\$p$} &
\shortstack[r]{Holm-adjusted\\$p$} \\
\midrule
\multicolumn{6}{@{}l}{\textit{Preference and intelligence choice}} \\
1 & 269 & 10 (3.7\%)  & 23 (8.6\%) & $.035$   & $.140$   \\
2 & 241 & 10 (4.1\%)  & 13 (5.4\%) & $.678$   & $1.000$  \\
3 & 295 & 62 (21.0\%) & 6 (2.0\%)  & $<.001$  & $<.001$  \\
\addlinespace
\multicolumn{6}{@{}l}{\textit{Writing quality and intelligence ratings}} \\
1 & 392 & 12 (3.1\%)  & 17 (4.3\%) & $.458$   & $1.000$  \\
2 & 364 & 14 (3.8\%)  & 14 (3.8\%) & $1.000$  & $1.000$  \\
3 & 381 & 39 (10.2\%) & 6 (1.6\%)  & $<.001$  & $<.001$  \\
\bottomrule
\end{tabular*}
\par\smallskip
\begin{minipage}{\linewidth}
\footnotesize
\textit{Note.} Percentages use all paired responses in each row. In the first
panel, we exclude readers who could not decide in which version the student
sounded more intelligent. In the second, we include everyone who provided
both ratings. Ties count toward the denominator but neither direction of
disagreement. Among readers whose judgments favored different versions,
two-sided exact binomial tests assess whether the two directions were equally
likely. The last column adjusts for the six exploratory tests in this table.
\end{minipage}
\end{table}

We used two-sided exact binomial tests to compare the two directions of disagreement at each revision level for each pair of judgments. Table~\ref{tab:paired_judgments} reports the unadjusted $p$ values and those adjusted for the six exploratory comparisons using Holm's method. We repeated the test for writing quality and intelligence among the 137 participants at Level 3 who were told about AI assistance and correctly identified the original. Of these participants, 18 rated the revision lower in quality but the student higher in intelligence, and two did the reverse ($p=.0004$). A separate Pearson test compared the direction of disagreement across all three levels among the 102 participants whose ratings favored different versions ($\chi^2(2)=18.79$, $p<.001$). This test concerns the direction of disagreement conditional on its occurrence.

At Level 3, 14 readers preferred the first applicant's original essay but thought the student sounded more intelligent in the revision. None made the opposite pair of judgments. The corresponding counts for the other two applicants were 30 and 5, and 18 and 1. For writing quality and intelligence ratings, the counts were 10 and 1, 13 and 4, and 16 and 1, respectively.

We repeated both comparisons including everyone who answered both questions ($n=392$, 364, and 381 at Levels 1, 2, and 3, respectively). We coded a preference for the original and a judgment of greater intelligence in the revision as $+1$, the reverse as $-1$, and all other pairs of answers, including indecision, as zero. We did the same for ratings of quality and intelligence, coding ties as zero.

For preference, the difference between the percentages giving the two combinations of answers went from $-3.3$ percentage points at Level 1 to $14.7$ at Level 3, a change of $18.0$ points (95\% CI $[13.1, 22.9]$). For writing quality it went from $-1.3$ to $8.7$ points, a change of $9.9$ points (95\% CI $[5.6, 14.2]$). We compared Level 3 with each of the other levels for both outcomes using two-sided Welch tests (all four Holm-adjusted $p < .001$). These comparisons are exploratory and the intervals are pointwise.

We also regressed the difference in intelligence ratings on the difference in quality ratings ($n=1{,}137$), allowing intercepts and slopes to vary by level and adjusting for essay, disclosure, and text length. At a quality difference of zero, the estimated intelligence differences were $+0.07$, $-0.44$, and $+1.79$ points at Levels 1, 2, and 3. Only nine readers at Level 3 rated the two versions equally well written. The Level 3 estimate depends heavily on the fitted relationship (HC3 $p=.020$, Holm-adjusted $p=.101$ across the three estimates and the two comparisons with Level 3). Since revision could itself influence perceptions of quality, we interpret this comparison descriptively.

\clearpage
\subsection*{Beliefs About Language and Intelligence}

We asked participants to indicate their agreement with the statements in Table~\ref{tab:survey_wording} on a seven-point scale. The personal endorsement index averages the first five items in their original coding. The sixth item was omitted. We averaged the last two statements to measure how participants thought other people and institutions evaluated writing.

\begin{table}[htbp]
\centering
\caption{Survey items on language and intelligence}
\label{tab:survey_wording}
\small
\linespread{1}\selectfont\renewcommand{\arraystretch}{1.2}
\begin{tabular}{@{}lp{.80\linewidth}@{}}
\toprule
Item & Statement \\
\midrule
Q27\_1 & People who use longer words and longer sentences are generally more intelligent. \\
Q27\_2 & You can tell how smart someone is by the kinds of words they use. \\
Q27\_3 & You can tell how smart someone is by the size and diversity of their vocabulary. \\
Q27\_4 & Simple, direct writing is as much a sign of intelligence as elaborate, verbose writing. \\
Q27\_5 & When someone speaks or writes at a ``higher grade level,'' it usually means they are smarter. \\
Q27\_6 & How someone writes is a poor indicator of their actual intelligence. \\
\midrule
Q57\_1 & Most people would assume someone is more intelligent if their writing uses longer words and more formal language. \\
Q57\_2 & In formal evaluations like admissions or hiring, writing that uses longer words and more formal language tends to be favored over simple, direct writing. \\
\bottomrule
\end{tabular}
\end{table}

The survey did not include parallel questions about participants' own beliefs, other people's beliefs, and institutional practices. We therefore report a paired comparison of two indices. The difference between them may also reflect differences in item wording.

Agreement with the statement about simple, direct writing (Q27\_4) was negatively correlated with the sum of the other four items ($r=-.22$). Cronbach's $\alpha$ increased from .68 to .85 when we omitted this item and to .80 when we reversed its coding (Table~\ref{tab:belief_diagnostics}).

\begin{table}[htbp]
\centering
\caption{Item-level diagnostics for the language--intelligence belief scale}
\label{tab:belief_diagnostics}
\small
\begin{adjustbox}{max width=\linewidth}
\begin{tabular}{lrrrr}
\toprule
Item (abbreviated) & Mean & SD & Item-rest $r$ & $\alpha$ if deleted \\
\midrule
Q27\_1. Longer words and sentences & 3.71 & 1.46 & .51 & .59 \\
Q27\_2. Word choice & 4.60 & 1.37 & .72 & .49 \\
Q27\_3. Size and diversity of vocabulary & 4.84 & 1.33 & .71 & .50 \\
Q27\_4. Simple, direct writing & 5.35 & 1.27 & -.22 & .85 \\
Q27\_5. Grade level & 4.41 & 1.38 & .62 & .53 \\
\bottomrule
\end{tabular}
\end{adjustbox}

\begin{minipage}{0.92\textwidth}
\footnotesize
\textit{Note.} $N=1{,}112$. Item-rest $r$ is the correlation between each item and the sum of the remaining items. Cronbach's $\alpha$ for the preregistered five-item scale is .68.
\end{minipage}
\end{table}

With Q27\_4 omitted, the mean for the two questions about others and institutions was 5.08, compared with 4.39 for personal endorsement (paired $t=18.25$, $p<.001$, $d=.55$). Reversing the coding of Q27\_4 also widened the difference relative to the original specification. The four-item index was weakly associated with education ($r=.02$, $p=.498$). Differences by gender, race, and income category were statistically insignificant. Treating income as an ordered variable yielded a small positive association ($r=.07$, $p=.031$).

Table~\ref{tab:belief_item_moderation} reports the interaction between each item and revision level, coded 1 through 3. When we included all five interactions in the same pooled model, only the interaction involving longer words and sentences remained statistically significant ($b=1.92$, $p=.007$, Holm-adjusted $p=.036$ across the five interactions).

We adjusted the fifteen $p$ values in Table~\ref{tab:belief_item_moderation} together and did the same for the fifteen corresponding tests using the change in Flesch--Kincaid grade level. The pooled interaction involving longer words and sentences was the only one with an adjusted $p$ value below .05 in either set. Grouping all thirty tests together yielded Holm-adjusted $p$ values of .054 for both estimates and Benjamini--Hochberg adjusted values of .027 for both. The two specifications use the same readers and essays.

\begin{table}[htbp]
\centering
\caption{Item-level moderation of Study 2 intelligence ratings}
\label{tab:belief_item_moderation}
\small
\begin{adjustbox}{max width=\textwidth}
\begin{tabular}{lrrrrrr}
\toprule
& \multicolumn{2}{c}{Introduction} & \multicolumn{2}{c}{Full essay} & \multicolumn{2}{c}{Pooled} \\
\cmidrule(lr){2-3}\cmidrule(lr){4-5}\cmidrule(lr){6-7}
Item & $b$ & $p$ & $b$ & $p$ & $b$ & $p$ \\
\midrule
Q27\_1. Longer words and sentences & 1.79 & .023 & 1.71 & .051 & 1.79 & .0018 \\
Q27\_2. Word choice & 0.75 & .422 & 0.21 & .785 & 0.45 & .458 \\
Q27\_3. Size and diversity of vocabulary & 1.32 & .136 & 0.69 & .399 & 1.06 & .073 \\
Q27\_4. Simple, direct writing & -0.33 & .717 & -2.58 & .0037 & -1.46 & .021 \\
Q27\_5. Grade level & 0.73 & .411 & 0.85 & .319 & 0.83 & .166 \\
\bottomrule
\end{tabular}
\end{adjustbox}

\begin{minipage}{0.94\textwidth}
\footnotesize
\textit{Note.} Entries are the revision-level $\times$ item interaction from separate OLS models predicting the revised-minus-original intelligence rating. Models include disclosure and stimulus fixed effects; pooled models additionally include a text-length indicator. HC3 robust standard errors are used. The displayed $p$ values are unadjusted.
\end{minipage}
\end{table}

In the pooled sample, the interaction between the four-item index and revision level was positive ($b=1.53$, $p=.044$, adjusted $p=.393$), as was the interaction with the measured change in grade level ($b=.54$, $p=.021$, adjusted $p=.213$). The interaction with revision level fell short of statistical significance when we analyzed the introductions ($p=.112$) and full essays ($p=.250$) separately. We adjusted for twelve comparisons (two alternative ways of scoring the index, three samples, and two measures of revision). We retain the five-item index for the primary analysis and treat the alternative specifications as sensitivity checks.

\subsection*{Attitudes Toward AI and Disclosure}

Participants averaged 5.71 ($SD=2.39$) on the four-item measure of attitudes toward AI, which ranged from 1 to 10. Higher scores indicate more favorable attitudes. Table~\ref{tab:ai_attitudes_disclosure} reports the preregistered exploratory analyses of whether responses to disclosure varied with these attitudes.

\begin{table}[htbp]
\centering
\caption{AI attitudes as a moderator of AI-disclosure effects}
\label{tab:ai_attitudes_disclosure}
\small
\begin{adjustbox}{max width=\linewidth}
\begin{tabular}{llrr}
\toprule
Outcome & Interaction estimate & $p$ & BH $q$ \\
\midrule
Intelligence rating & $b=1.21$ & .025 & .035 \\
Writing quality & $b=1.40$ & .020 & .035 \\
SAT estimate & $b=11.99$ & .031 & .036 \\
Preference & OR $=1.12$ & .024 & .035 \\
Submission & OR $=1.14$ & .012 & .035 \\
Admission & OR $=1.14$ & .013 & .035 \\
Intelligence choice & OR $=1.11$ & .100 & .100 \\
\bottomrule
\end{tabular}
\end{adjustbox}

\begin{minipage}{0.94\textwidth}
\footnotesize
\textit{Note.} Continuous outcomes are estimated with OLS and HC3 robust standard errors; binary outcomes use logistic regression. The interaction estimate gives the change in the disclosure effect associated with a one-point increase in positive AI attitudes. All models control for revision level, stimulus, and text length. For the intelligence choice, we exclude respondents who selected ``Cannot decide.'' BH $q$ values use the Benjamini--Hochberg procedure across the seven displayed interactions.
\end{minipage}
\end{table}

For admissions decisions, the estimated odds ratio for disclosure was .59 (95\% CI [.42, .83], $p=.002$) one standard deviation below the mean attitude score, .80 (95\% CI [.63, 1.02], $p=.068$) at the mean, and 1.09 (95\% CI [.77, 1.53], $p=.633$) one standard deviation above it. The corresponding interactions with prior use of AI to revise writing ($p=.887$) and to prepare high-stakes documents ($p=.507$) were statistically insignificant.

\end{document}